\documentclass[10pt,twocolumn,floatfix,altaffilletter,superscriptaddress,tightenlines,showpacs,showkeys,preprintnumbers,nofootinbib]{revtex4-2}
\pdfoutput=1
\usepackage[colorlinks=true,citecolor=blue,linkcolor=blue,breaklinks=true,linktoc=none]{hyperref}
\usepackage{amsmath,amssymb}
\usepackage{epsfig} 
\usepackage{graphicx}
\usepackage{url}
\usepackage{color}
\usepackage{multirow}
\usepackage{placeins}
\usepackage{float}
\usepackage[dvipsnames]{xcolor}
 \usepackage{booktabs} 
\usepackage{braket}
\usepackage{float}
\usepackage{slashed,tabularray}
\hypersetup{
  colorlinks=true,
  linkcolor=red,
  filecolor=magenta,   
  urlcolor=blue,
  citecolor=blue,
}

\hypersetup{colorlinks,linkcolor={blue},citecolor={teal},urlcolor={violet}}

\allowdisplaybreaks

\bibpunct{[}{]}{,}{n}{}{,}

\def\beq{\begin{equation}}
\def\eeq{\end{equation}}
\def\bea{\begin{eqnarray}}
\def\eea{\end{eqnarray}}
\makeatletter
\@addtoreset{equation}{section}

\newcommand{\INFN}{INFN - Sezione di Napoli, Complesso Universitario Monte S. Angelo, I-80126 Napoli, Italy}
\newcommand{\UNINA}{Dipartimento di Fisica "Ettore Pancini", Università degli studi di Napoli ``Federico II'', Complesso Universitario Monte S. Angelo, I-80126 Napoli, Italy}
\newcommand{\SSM}{Scuola Superiore Meridionale, Università degli studi di Napoli ``Federico II'', Largo San Marcellino 10, 80138 Napoli, Italy}
\newcommand{\JSI}{Jo\v{z}ef Stefan Institute, Jamova 39, 1000 Ljubljana, Slovenia}

\begin{document}

\title{Identifying Pre-BBN Kination with Cosmic-String Gravitational Waves: From LISA to LISA--ET}
\author{Marco Chianese}
    \email{m.chianese@ssmeridionale.it}
    \affiliation{\SSM}
    \affiliation{\INFN}
\author{Satyabrata Datta}
    \email{satyabrata.datta@ijs.si}
    \affiliation{\JSI}
\author{Gennaro Miele}
    \email{miele@na.infn.it}
    \affiliation{\UNINA}
    \affiliation{\INFN}
    \affiliation{\SSM}
\author{Rome Samanta}
    \email{samanta@na.infn.it}
    \affiliation{\SSM}
    \affiliation{\INFN}
\author{Ninetta Saviano}
    \email{nsaviano@na.infn.it}
    \affiliation{\INFN}
    \affiliation{\SSM}

\begin{abstract}
The pre-Big Bang Nucleosynthesis (BBN)  expansion history remains only weakly constrained. Using gravitational waves from cosmic strings, we test whether radiation domination holds against an early kination epoch through Bayesian model selection, while marginalizing over instrumental noise and astrophysical foregrounds.
We find that the Laser
Interferometer Space Antenna (LISA) alone can identify kination only within a limited region of parameter space, most notably when the transition occurs close to BBN. By combining observations from LISA and the Einstein Telescope (ET), we leverage the kination-induced enhancement at higher frequencies, thereby enlarging the identifiable region and improving the reconstruction of both the string tension and the transition temperature compared with either detector acting alone. Overall, our results demonstrate how multiband gravitational-wave spectroscopy provides a powerful probe of nonstandard pre-BBN expansion histories.
\end{abstract}

\maketitle

{\it\bf Introduction.}
The expansion history of the Universe prior Big Bang
Nucleosynthesis (BBN) remains largely unexplored
\cite{Kawasaki:1999na,Kawasaki:2000en,Hannestad:2004px,
Hasegawa:2019jsa}. While successful BBN requires the standard radiation-dominated evolution to be in place at temperatures of order a few MeV, the equation of state at earlier times is only weakly constrained. This permits  nonstandard
post-inflationary epochs, including kination
($w=1$), in which the kinetic energy of
a scalar field dominates the energy density
\cite{Spokoiny:1993kt,Joyce:1996cp,Bernal:2020ywq, Gouttenoire:2021jhk,
Garcia:2024zir,Ghoshal:2025emq}.
Such a component redshifts as $a^{-6}$ and can
therefore precede radiation domination while
leaving an imprint on relics produced during
the early expansion history.

Cosmic-string gravitational waves (GWs) provide a promising avenue for probing this otherwise inaccessible epoch. A scaling string network continuously
produces loops, and their  GW emission generates
a stochastic background spanning many
decades in frequency
\cite{Vilenkin:1981bx,Vachaspati:1984gt}.
Since this spectrum accumulates contributions
from different stages of cosmic evolution,
its shape is sensitive to departures from
radiation domination
\cite{Cui:2017ufi,Cui:2018rwi,Gouttenoire:2019kij,
Guedes:2018afo,Samanta:2021zzk}.
In particular, kination leads to a characteristic enhancement at high frequencies above a spectral break determined by the temperature  $T_{\rm end}$ at which
radiation domination is restored.

However, the detection of a cosmic-string gravitational-wave background does not unambiguously establish the presence of kination. Within a limited frequency band,
the cosmological deformation can be partially
degenerate with string tension $G\mu$,
instrumental noise, and astrophysical
foregrounds. This is particularly relevant
for LISA, where unresolved Galactic binaries 
and extragalactic compact binaries contribute
to the stochastic signal
\cite{Caprini:2019pxz,Flauger:2020qyi,
Caprini:2024hue,LISACosmologyWorkingGroup:2025vdz}.
Consequently, statistically significant gravitational-wave background can be consistent with both standard radiation domination and a nonstandard expansion history. The key challenge is therefore
\emph{cosmological identification}, rather
than signal detectability alone.

\begin{figure}[t]
    \centering
    \includegraphics[width=\linewidth]
    {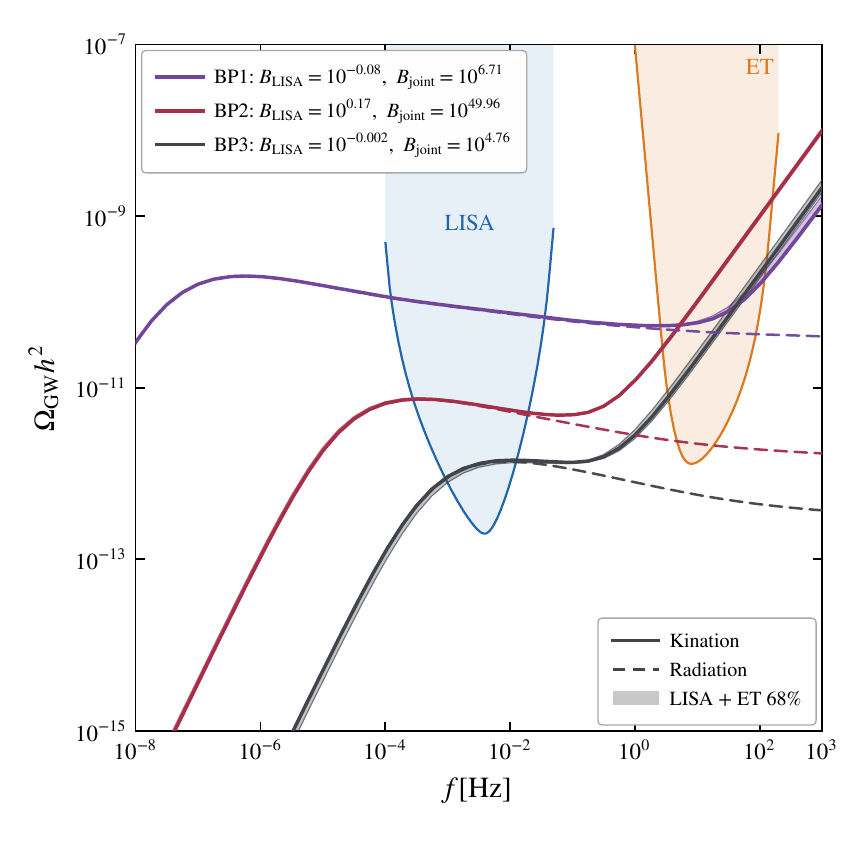}
    \caption{\textbf{Benchmark GW spectra.}
    Representative cosmic-string GW spectra for
    standard radiation domination and an early
    kination epoch. The benchmarks BP1--BP3
    illustrate different regions of the
    $(T_{\rm end},G\mu)$ parameter space,
    where $T_{\rm end}$ is the temperature at
    which kination ends and $G\mu$ denotes the
    dimensionless string tension.
    LISA and ET probe complementary frequency
    intervals, with ET extending the observational
    reach toward the high-frequency enhancement
    characteristic of kination.
    }
    \label{fig:spectra}
\end{figure}

In this Letter, we investigate whether
LISA \cite{lisa,Armano:2018kix,Dimitriou:2025bvq} can identify
a pre-BBN kination epoch using
nuisance-marginalized Bayesian model selection
between radiation-dominated and
kination-modified cosmic-string spectra.
By mapping the evidence across the
$(T_{\rm end},G\mu)$ plane, we find that
LISA alone discriminates between these
histories only within a restricted region,
particularly when kination ends near BBN.
At higher transition temperatures,
the characteristic high-frequency enhancement becomes
increasingly difficult to resolve
within the LISA band.

To this end, observations from the Einstein
Telescope (ET) \cite{et,ET:2025xjr,Marriott-Best:2024anh} can help overcome this limitation. We demonstrate how, by probing the high-frequency continuation of the same cosmic-string spectrum, ET provides complementary information that strengthens Bayesian identification and improves the reconstruction of the string tension and the kination transition temperature beyond what is achievable with either detector alone.

\begin{figure*}
    \centering
    \includegraphics[width=.5\linewidth]{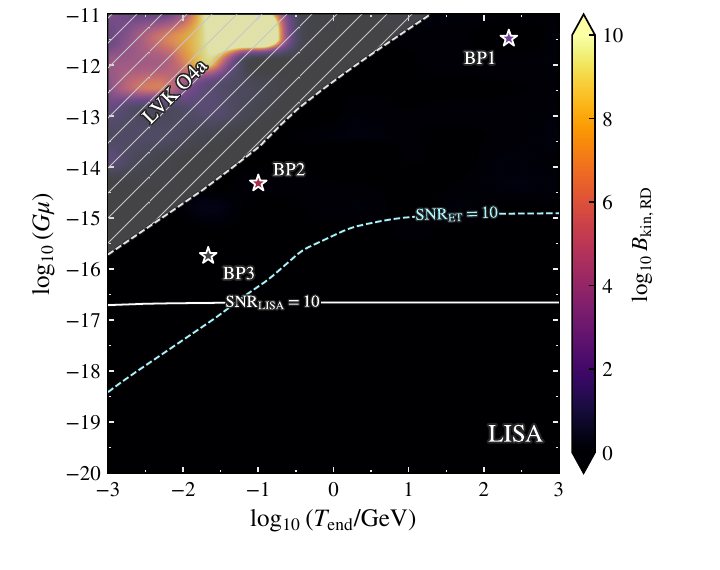}\includegraphics[width=.5\linewidth]{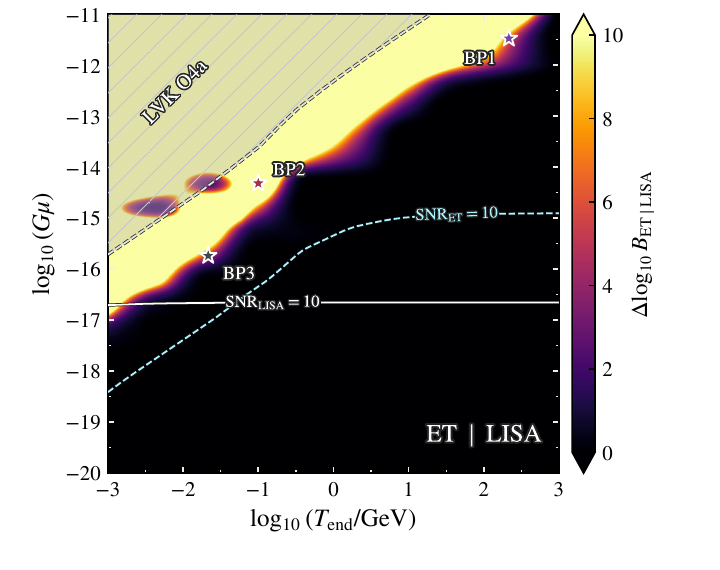}
\caption{
\textbf{Bayesian identification of kination.}
LISA-only Bayes factor (left) and additional
ET contribution, $\Delta\log_{10}B_{\rm ET|LISA}$
(right), across the $(T_{\rm end},G\mu)$ plane.
Hatching indicates the LVK O4a exclusion;
solid white and dashed cyan contours mark
${\rm SNR}_{\rm LISA}=10$ and
${\rm SNR}_{\rm ET}=10$, respectively.
Stars denote BP1--BP3.}


\label{fig:bayes}

\end{figure*}

{\it\bf Cosmic-string gravitational waves in a kination
background.} 
We consider Nambu--Goto cosmic strings, whose
oscillating loops generate a broadband stochastic
GW background
\cite{Vilenkin:1981bx,Vachaspati:1984gt,
Blanco-Pillado:2013qja,Blanco-Pillado:2017oxo}.
Loops are produced with initial length
$l_i=\alpha t_i$ and subsequently evolve as
$l(t)=\alpha t_i-\Gamma G\mu(t-t_i)$,
where $\alpha=0.1$ and $\Gamma\simeq50$.
Radiation emitted in the $k$-th harmonic at
time $t$ is observed today at
$f=2k\,a(t)/[a_0l(t)]$.
By summing over loop production and emission
epochs, we obtain the present-day GW spectrum, which is given by
\begin{equation}
\Omega_{\rm GW}(f)=
\sum_{k=1}^{k_{\rm max}}
\frac{2k\,\mathcal{F}_{\alpha}G\mu^2\Gamma_k}
{f\rho_c\alpha(\alpha+\Gamma G\mu)}
\,\mathcal{I}_k(f),
\label{eq:omega_gw_ng}
\end{equation}
where
\begin{equation}
\mathcal{I}_k(f)
=
\int_{t_F}^{t_0} dt\,
\left(\frac{a}{a_0}\right)^5
\frac{A_\beta(t_i)}{t_i^4}
\left(\frac{a_i}{a}\right)^3
\Theta(t_i-t_{\rm scl}) .
\label{eq:Ik_ng}
\end{equation}
Here $a=a(t)$, $a_i=a(t_i)$,
$\rho_c$ is the present critical energy density,
$\mathcal{F}_\alpha=0.1$ denotes the fraction of
long-string energy transferred into large loops \cite{Blanco-Pillado:2017oxo},
and $A_\beta$ is the loop-production efficiency.
We assume cusp-dominated emission,
$\Gamma_k=\Gamma k^{-4/3}/\zeta(4/3)$
\cite{Damour:2001bk}.
The network evolution and loop-production
efficiency are evaluated within the
velocity-dependent one-scale (VOS) framework
\cite{Martins:1996jp,Martins:2000cs,
Sousa:2013aaa,Auclair:2019wcv,Sousa:2020sxs},
with computational details given in
Appendix~\ref{app:vos}.

We introduce an early kination epoch
($w=1$), during which the dominant
energy density evolves as
$\rho_{\rm kin}\propto a^{-6}$,
ending at temperature $T_{\rm end}$
when radiation domination is restored.
The radiation-dominated reference model
uses the same cosmic-string prescription
without the kination interval.
The modified expansion history alters
the loop-production and emission integrals,
generating a characteristic high-frequency
enhancement above the transition-dependent
spectral break
\cite{Cui:2018rwi,Samanta:2021zzk},
\begin{equation}
f_{\rm brk}^{\rm kin}
\simeq
0.08\,{\rm Hz}
\left(\frac{10^{-12}}{G\mu}\right)^{1/2}
\left(\frac{T_{\rm end}}{\rm GeV}\right).
\label{eq:f_break_kin}
\end{equation}
For the adopted network prescription,
the enhanced branch exhibits an
approximately linear rise,
$\Omega_{\rm GW}(f)\propto f$,
over the relevant asymptotic regime.
Consequently, $T_{\rm end}$ determines
the characteristic location of the
spectral deformation, while $G\mu$
controls its normalization and also
enters the break frequency.

The ultraviolet continuation depends
on the onset of kination, the earliest
epoch of network scaling, and possible
particle-emission channels
\cite{Matsunami:2019fss,Auclair:2019jip,Samanta:2021zzk}.
For a kination onset temperature
$T_{\rm start}$ and string-formation
temperature $T_F$, the earliest scaling
epoch is characterized by
$T_{\rm scl}=\min(T_{\rm start},T_F)$.
The associated frequency scale is
\begin{equation}
f_{\rm NG}^{\rm scl}
\simeq 4.5\times10^9\,{\rm Hz}
\left(\frac{10^{-12}}{G\mu}\right)^{1/2}
\left(\frac{T_{\rm scl}}{10^{10}\,{\rm GeV}}\right).
\label{eq:f_scaling_cutoff}
\end{equation}
Additional ultraviolet suppression may
arise from string microphysics.
Our analysis focuses on scenarios in
which the kination-enhanced branch
extends through the ET observational
band. The Bayesian forecasts therefore
probe the identifiability of this
spectral feature without specifying
a unique ultraviolet completion.
Consistency with BBN bound on the
integrated GW energy density \cite{Peimbert:2016bdg} remains
dependent on that completion and is
not established by the present forecasts.

{\it\bf Nuisance-marginalized Bayesian identification
and reconstruction.}
We compare two competing hypotheses for the
cosmic-string gravitational-wave background.
The first assumes the standard radiation-dominated
expansion history,
\begin{equation}
{\cal M}_{\rm rad}:\qquad
\Omega_{\rm CS}(f)
=
\Omega_{\rm CS}^{\rm rad}(f;G\mu),
\end{equation}
while the second includes an early kination epoch,
\begin{equation}
{\cal M}_{\rm kin}:\qquad
\Omega_{\rm CS}(f)
=
\Omega_{\rm CS}^{\rm kin}
(f;G\mu,T_{\rm end}).
\end{equation}
 We adopt a one-parameter cosmic-string
network model, keeping the loop-size prescription,
GW emission model, and remaining network
parameters fixed. The kination hypothesis
therefore introduces one additional cosmological
parameter, allowing its identifiable region
to be mapped in the $(T_{\rm end},G\mu)$ plane.

For LISA, we employ a frequency-domain
time-delay-interferometry (TDI) likelihood
\cite{Tinto:2004wu,McNamara:2008zz,
Armano:2018kix,Caprini:2019pxz,
Flauger:2020qyi,Caprini:2024hue,
Datta:2026fav,Datta:2026ffs,
Datta:2026hka,Datta:2026udh}.
The stochastic signal and instrumental contributions are modeled in the (A), (E), and (T) channels, with (T) acting as an approximately signal-insensitive channel over the relevant frequency range.

In addition to the cosmic-string component,
the model includes instrumental noise,
the unresolved Galactic double-white-dwarf
foreground, and an extragalactic compact-binary
background
\cite{Korol:2021pun,Korol:2020lpq,
Liu:2023qap,Chen:2023zkb,Phinney:2001di,
Regimbau:2011rp,Babak:2023lro,
Lehoucq:2023zlt}.
The LISA nuisance sector comprises eight
parameters: $(N_{\rm acc},\delta x)$ for
instrumental noise,
$(A_1,\alpha_1,A_2,\alpha_2)$ for the
Galactic foreground, and
$(\Omega_{\rm ast},\varepsilon)$ for the
extragalactic compact-binary contribution.

For ET, we employ a stochastic cross-correlation likelihood that includes the same cosmic-string component and extragalactic compact-binary foreground, but neglects the Galactic double-white-dwarf contribution. In the joint LISA–ET analysis, the cosmological parameters and compact-binary foreground parameters are shared between the two observatories, whereas the instrumental and Galactic foreground nuisance parameters are treated as detector-specific\footnote{We perform parameter-space exploration using \texttt{dynesty} \cite{Speagle:2019ivv}.}. The explicit likelihoods,
spectral templates, and prior ranges are
provided in Appendix~\ref{app:lisaET_likelihood}.

For a detector configuration $D$ and cosmological
hypothesis ${\cal M}_X$, with
$X\in\{{\rm rad},{\rm kin}\}$, the Bayesian
evidence is
\begin{equation}
Z_X^D
=
\int d\boldsymbol{\vartheta}_X\,
{\cal L}_D
(d_D|\boldsymbol{\vartheta}_X,{\cal M}_X)
\pi_X(\boldsymbol{\vartheta}_X),
\label{eq:evidence}
\end{equation}
where $\boldsymbol{\vartheta}_X$ includes the
cosmological and nuisance parameters of the
corresponding hypothesis. Thus, the evidence
automatically marginalizes over foreground
and instrumental-noise uncertainties.

The model-selection statistic is the logarithmic
Bayes factor
\begin{equation}
\log_{10}B_{\rm kin,rad}^{D}
=
\log_{10}
\frac{Z_{\rm kin}^{D}}{Z_{\rm rad}^{D}}.
\label{eq:bayes_factor}
\end{equation}
Positive values favor kination, negative values
favor radiation domination, and values near zero
indicate comparable Bayesian support for the
two hypotheses. Unlike a signal-detection
statistic, the Bayes factor measures whether
the additional spectral structure associated
with kination is warranted by the data after
accounting for the parameter priors and
nuisance uncertainties.

Assuming conditional independence of the LISA
and ET observations, their joint likelihood
factorizes as
\begin{equation}
{\cal L}_{\rm LISA+ET}
=
{\cal L}_{\rm LISA}\,
{\cal L}_{\rm ET}.
\label{eq:joint_likelihood}
\end{equation}
The additional model-discriminating contribution
from ET is quantified by
\begin{align}
\Delta\log_{10}B_{\rm ET|LISA}
&=
\log_{10}B_{\rm kin,rad}^{\rm LISA+ET}
-
\log_{10}B_{\rm kin,rad}^{\rm LISA}.
\label{eq:delta_bayes}
\end{align}
For consistent priors across the standalone
and joint analyses, this difference can also
be expressed as
\begin{equation}
\boxed{
\Delta\log_{10}B_{\rm ET|LISA}
=
\log_{10}
\frac{
p(d_{\rm ET}|d_{\rm LISA},{\cal M}_{\rm kin})
}{
p(d_{\rm ET}|d_{\rm LISA},{\cal M}_{\rm rad})
}
}.
\label{eq:conditional_bayes}
\end{equation}
It therefore measures how strongly the ET
data, conditioned on the information already
obtained from LISA, discriminate between the
two expansion histories. A positive value
provides additional support for kination,
while a negative value shifts the relative
evidence toward radiation domination.
\begin{figure*}[t]
    \centering
    \includegraphics[width=.5\linewidth]{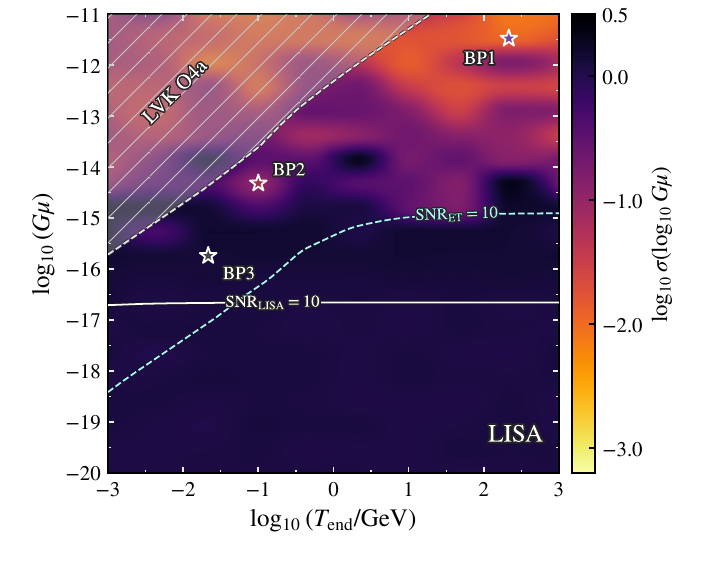}\includegraphics[width=.5\linewidth]{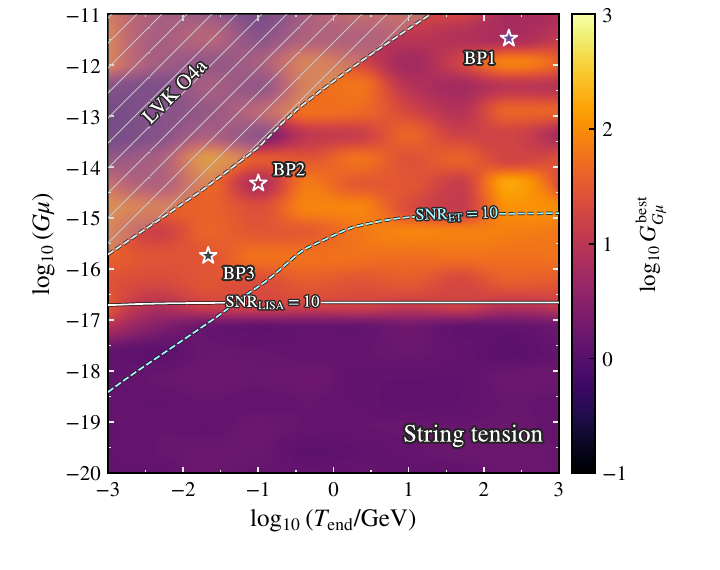}
    
\caption{
\textbf{Cosmic-string tension reconstruction.}
LISA-only uncertainty
$\log_{10}\sigma(\log_{10}G\mu)$ (left)
and joint reconstruction gain
$\log_{10}G_{G\mu}^{\rm best}$ (right).
Positive gain indicates improvement over
both standalone detectors.
Hatching, SNR contours, and benchmark markers
follow Fig.~\ref{fig:bayes}.
}
\label{fig:reconstruction}

\end{figure*}
Model identification and parameter reconstruction
are complementary aspects of the inference.
To quantify the latter, we consider the
posterior distributions conditional on
${\cal M}_{\rm kin}$. For
$\theta_j\in\{T_{\rm end},G\mu\}$, we define
the marginalized logarithmic posterior width
\begin{equation}
s_{\theta_j}^{D}
\equiv
{\rm Std}\!
\left[
\log_{10}\theta_j
\mid d_D,{\cal M}_{\rm kin}
\right].
\label{eq:posterior_width}
\end{equation}
The improvement relative to a standalone
detector $D_i$ is
\begin{equation}
{\cal I}_{\theta_j}^{D_i}
=
\frac{s_{\theta_j}^{D_i}}
{s_{\theta_j}^{\rm LISA+ET}},
\qquad
D_i\in\{{\rm LISA},{\rm ET}\}.
\label{eq:gmu_improvement}
\end{equation}

To isolate gains beyond the more informative
standalone observation, we further introduce
\begin{equation}
\boxed{
G_{\theta_j}^{\rm best}
=
\frac{
\min\left(
s_{\theta_j}^{\rm LISA},
s_{\theta_j}^{\rm ET}
\right)
}{
s_{\theta_j}^{\rm LISA+ET}
}
}.
\label{eq:gain_best}
\end{equation}
Values $G_{\theta_j}^{\rm best}>1$
indicate that the joint network provides a
narrower marginalized posterior than either
standalone detector.

The distinction between model selection and
parameter reconstruction is essential.
A narrow posterior for $G\mu$ does not
necessarily imply evidence for kination because
LISA may accurately determine the string
tension while remaining unable to distinguish
the kination-modified spectrum from its
radiation-dominated counterpart.
Conversely, the ET frequency band can provide
additional sensitivity to the spectral
deformation associated with the stiff epoch,
improving both the Bayesian preference for
kination and the reconstruction of its
physical parameters.

We evaluate these quantities using synthetic
data generated under ${\cal M}_{\rm kin}$ at
each point of the $(T_{\rm end},G\mu)$ grid.
The same simulated observations are analyzed
under both competing cosmological hypotheses,
with the corresponding nuisance sectors
marginalized consistently. This procedure
separates three physically distinct questions:
whether a cosmic-string background is
detectable, whether its parameters are
reconstructable, and whether the gravitational-wave
data can identify the nonstandard pre-BBN
expansion history responsible for the signal.

{\it\bf Results and discussion.}
Figure~\ref{fig:spectra} illustrates the physical
origin of our test. Unlike the approximately flat
radiation-era cosmic-string GW spectrum, kination
produces a high-frequency enhancement whose
characteristic break depends on $G\mu$ and $T_{\rm end}$.
LISA and ET probe different portions of this
broadband signal. The three benchmarks BP1--BP3,
ordered from stronger to weaker LISA signal
strength, illustrate how detectability,
cosmological identification, and parameter
reconstruction can differ.
\begin{figure}[t]
\centering
\includegraphics[width=\linewidth]
{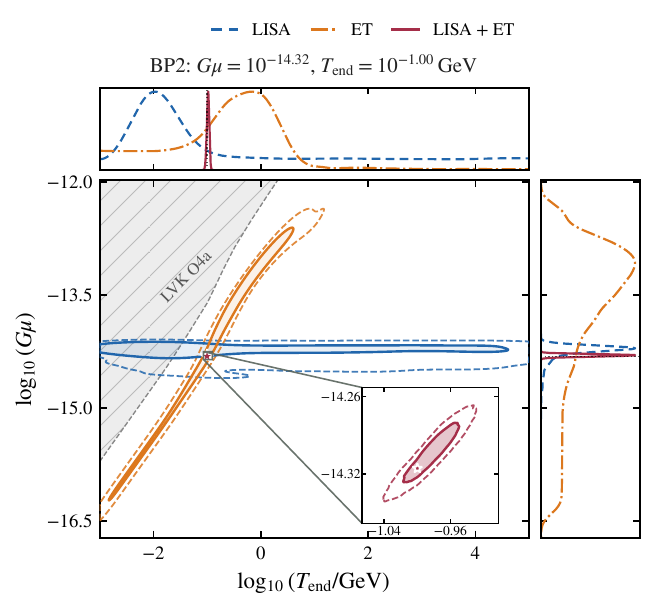}

\caption{
\textbf{Multiband degeneracy breaking at BP2.}
LISA-only (blue dashed), ET-only (orange
dash-dotted), and joint LISA--ET (magenta)
posteriors for $(\log_{10}T_{\rm end},
\log_{10}G\mu)$.
Complementary degeneracy directions yield
a sharply localized joint posterior.
The star marks the injected parameters;
the inset magnifies the joint credible region.
}
\label{fig:bp2_post}
\end{figure}
We show in Fig.~\ref{fig:bayes} our principal result represented  the Bayesian
identification map.
LISA alone provides strong evidence for
kination only within a restricted region,
mainly at low $T_{\rm end}$ and
sufficiently large $G\mu$. In this regime,
the kination-induced spectral deformation
extends into the LISA band. However, substantial fraction of the parameter space that yields the strongest LISA-only evidence overlaps with the region excluded by existing LVK O4a stochastic-background
constraints (hatched region) \cite{Virgo:2025aai}.
Outside this exclusion, the LISA-only
Bayes factor is generally small throughout
the displayed parameter grid.

This highlights an important tension: models that are most readily identifiable with LISA alone can also generate high-frequency gravitational-wave power that is already constrained by ground-based observations. Accordingly, a favorable LISA-only Bayes factor does not, by itself, establish an observationally viable kination scenario.

The inclusion of ET substantially alters this picture. The right panel of
Fig.~\ref{fig:bayes} displays
$\Delta\log_{10}B_{\rm ET|LISA}$, which quantifies the change in relative model evidence after incorporating ET data. Notably, significant positive contributions extend into regions outside the displayed LVK exclusion where LISA alone offers little discriminating power. This higher-frequency measurement therefore tests the kination-modified high-frequency continuation of a cosmic-string spectrum whose low-frequency behavior may remain consistent with radiation domination.

We next examine whether the same multiband information also enhances physical-parameter reconstruction.
Fig.~\ref{fig:reconstruction} presents
the LISA-only marginalized uncertainty
in $\log_{10}G\mu$ and the
best-standalone improvement factor
$G_{G\mu}^{\rm best}$.
The latter identifies regions where
the joint LISA--ET posterior is narrower
than both standalone reconstructions,
rather than merely outperforming the less sensitive detector. Substantial
gains occur where the two experiments
provide complementary constraints on
the underlying cosmic-string spectrum.
Importantly, these reconstruction
statistics are evaluated within the
kination hypothesis and do not
independently establish its Bayesian
preference over radiation domination.

The underlying mechanism is particularly transparent at BP2, where
$(T_{\rm end},G\mu)=
(10^{-1}\,{\rm GeV},10^{-14.32})$.
As shown in Fig.~\ref{fig:bp2_post},
the LISA-only posterior displays an
extended degeneracy in $T_{\rm end}$,
whereas ET constrains a differently
oriented combination of the transition
temperature and string tension.
Their overlap therefore yields a compact joint credible region centered near the injected parameters.

The remaining benchmarks, additional
$T_{\rm end}$ reconstruction maps,
principal-component and posterior
correlation diagnostics, together with
the full ten-dimensional corner plots
for BP1--BP3, are presented in the
Appendix \ref{app:additional_diagnostics}. These results provide a broader
characterization of the reconstructed parameter degeneracies, without obscuring the main message of the Letter.

Taken together, our findings identify three distinct levels of gravitational-wave information: (i) detecting a cosmic-string background; (ii) reconstructing its parameters; and (iii) identifying the nonstandard expansion history responsible for it. Neither detection nor accurate reconstruction of the overall amplitude suffices to establish the presence of kination. The key information comes from testing the correlated spectral prediction across widely separated frequency bands, while properly accounting for nuisance uncertainties and existing observational exclusions.

{\it\bf Acknowledgments:}

The work of SD is supported by the Slovenian Quantum Science Hub co-funded by the Marie Sk{\l}odowska-Curie Actions programme (GA-101177446) and the Slovenian Research and Innovation Agency (ARIS), contract number 5110-18/2025-5.

{\it \bf  AI Use Disclosure: }The authors used OpenAI ChatGPT to assist with development and testing of analysis scripts, figure preparation, and refining the manuscript. All the results were reviewed by the authors, who take full responsibility for the scientific content of this work.
\bibliography{bibliography}

\begin{thebibliography}{54}%
\makeatletter
\providecommand \@ifxundefined [1]{%
 \@ifx{#1\undefined}
}%
\providecommand \@ifnum [1]{%
 \ifnum #1\expandafter \@firstoftwo
 \else \expandafter \@secondoftwo
 \fi
}%
\providecommand \@ifx [1]{%
 \ifx #1\expandafter \@firstoftwo
 \else \expandafter \@secondoftwo
 \fi
}%
\providecommand \natexlab [1]{#1}%
\providecommand \enquote  [1]{``#1''}%
\providecommand \bibnamefont  [1]{#1}%
\providecommand \bibfnamefont [1]{#1}%
\providecommand \citenamefont [1]{#1}%
\providecommand \href@noop [0]{\@secondoftwo}%
\providecommand \href [0]{\begingroup \@sanitize@url \@href}%
\providecommand \@href[1]{\@@startlink{#1}\@@href}%
\providecommand \@@href[1]{\endgroup#1\@@endlink}%
\providecommand \@sanitize@url [0]{\catcode `\\12\catcode `\$12\catcode `\&12\catcode `\#12\catcode `\^12\catcode `\_12\catcode `\%12\relax}%
\providecommand \@@startlink[1]{}%
\providecommand \@@endlink[0]{}%
\providecommand \url  [0]{\begingroup\@sanitize@url \@url }%
\providecommand \@url [1]{\endgroup\@href {#1}{\urlprefix }}%
\providecommand \urlprefix  [0]{URL }%
\providecommand \Eprint [0]{\href }%
\providecommand \doibase [0]{https://doi.org/}%
\providecommand \selectlanguage [0]{\@gobble}%
\providecommand \bibinfo  [0]{\@secondoftwo}%
\providecommand \bibfield  [0]{\@secondoftwo}%
\providecommand \translation [1]{[#1]}%
\providecommand \BibitemOpen [0]{}%
\providecommand \bibitemStop [0]{}%
\providecommand \bibitemNoStop [0]{.\EOS\space}%
\providecommand \EOS [0]{\spacefactor3000\relax}%
\providecommand \BibitemShut  [1]{\csname bibitem#1\endcsname}%
\let\auto@bib@innerbib\@empty
\bibitem [{\citenamefont {Kawasaki}\ \emph {et~al.}(1999)\citenamefont {Kawasaki}, \citenamefont {Kohri},\ and\ \citenamefont {Sugiyama}}]{Kawasaki:1999na}%
  \BibitemOpen
  \bibfield  {author} {\bibinfo {author} {\bibfnamefont {M.}~\bibnamefont {Kawasaki}}, \bibinfo {author} {\bibfnamefont {K.}~\bibnamefont {Kohri}},\ and\ \bibinfo {author} {\bibfnamefont {N.}~\bibnamefont {Sugiyama}},\ }\bibfield  {title} {\bibinfo {title} {{Cosmological constraints on late time entropy production}},\ }\href {https://doi.org/10.1103/PhysRevLett.82.4168} {\bibfield  {journal} {\bibinfo  {journal} {Phys. Rev. Lett.}\ }\textbf {\bibinfo {volume} {82}},\ \bibinfo {pages} {4168} (\bibinfo {year} {1999})},\ \Eprint {https://arxiv.org/abs/astro-ph/9811437} {arXiv:astro-ph/9811437} \BibitemShut {NoStop}%
\bibitem [{\citenamefont {Kawasaki}\ \emph {et~al.}(2000)\citenamefont {Kawasaki}, \citenamefont {Kohri},\ and\ \citenamefont {Sugiyama}}]{Kawasaki:2000en}%
  \BibitemOpen
  \bibfield  {author} {\bibinfo {author} {\bibfnamefont {M.}~\bibnamefont {Kawasaki}}, \bibinfo {author} {\bibfnamefont {K.}~\bibnamefont {Kohri}},\ and\ \bibinfo {author} {\bibfnamefont {N.}~\bibnamefont {Sugiyama}},\ }\bibfield  {title} {\bibinfo {title} {{MeV scale reheating temperature and thermalization of neutrino background}},\ }\href {https://doi.org/10.1103/PhysRevD.62.023506} {\bibfield  {journal} {\bibinfo  {journal} {Phys. Rev. D}\ }\textbf {\bibinfo {volume} {62}},\ \bibinfo {pages} {023506} (\bibinfo {year} {2000})},\ \Eprint {https://arxiv.org/abs/astro-ph/0002127} {arXiv:astro-ph/0002127} \BibitemShut {NoStop}%
\bibitem [{\citenamefont {Hannestad}(2004)}]{Hannestad:2004px}%
  \BibitemOpen
  \bibfield  {author} {\bibinfo {author} {\bibfnamefont {S.}~\bibnamefont {Hannestad}},\ }\bibfield  {title} {\bibinfo {title} {{What is the lowest possible reheating temperature?}},\ }\href {https://doi.org/10.1103/PhysRevD.70.043506} {\bibfield  {journal} {\bibinfo  {journal} {Phys. Rev. D}\ }\textbf {\bibinfo {volume} {70}},\ \bibinfo {pages} {043506} (\bibinfo {year} {2004})},\ \Eprint {https://arxiv.org/abs/astro-ph/0403291} {arXiv:astro-ph/0403291} \BibitemShut {NoStop}%
\bibitem [{\citenamefont {Hasegawa}\ \emph {et~al.}(2019)\citenamefont {Hasegawa}, \citenamefont {Hiroshima}, \citenamefont {Kohri}, \citenamefont {Hansen}, \citenamefont {Tram},\ and\ \citenamefont {Hannestad}}]{Hasegawa:2019jsa}%
  \BibitemOpen
  \bibfield  {author} {\bibinfo {author} {\bibfnamefont {T.}~\bibnamefont {Hasegawa}}, \bibinfo {author} {\bibfnamefont {N.}~\bibnamefont {Hiroshima}}, \bibinfo {author} {\bibfnamefont {K.}~\bibnamefont {Kohri}}, \bibinfo {author} {\bibfnamefont {R.~S.~L.}\ \bibnamefont {Hansen}}, \bibinfo {author} {\bibfnamefont {T.}~\bibnamefont {Tram}},\ and\ \bibinfo {author} {\bibfnamefont {S.}~\bibnamefont {Hannestad}},\ }\bibfield  {title} {\bibinfo {title} {{MeV-scale reheating temperature and thermalization of oscillating neutrinos by radiative and hadronic decays of massive particles}},\ }\href {https://doi.org/10.1088/1475-7516/2019/12/012} {\bibfield  {journal} {\bibinfo  {journal} {JCAP}\ }\textbf {\bibinfo {volume} {12}},\ \bibinfo {pages} {012}},\ \Eprint {https://arxiv.org/abs/1908.10189} {arXiv:1908.10189 [hep-ph]} \BibitemShut {NoStop}%
\bibitem [{\citenamefont {Spokoiny}(1993)}]{Spokoiny:1993kt}%
  \BibitemOpen
  \bibfield  {author} {\bibinfo {author} {\bibfnamefont {B.}~\bibnamefont {Spokoiny}},\ }\bibfield  {title} {\bibinfo {title} {{Deflationary universe scenario}},\ }\href {https://doi.org/10.1016/0370-2693(93)90155-B} {\bibfield  {journal} {\bibinfo  {journal} {Phys. Lett. B}\ }\textbf {\bibinfo {volume} {315}},\ \bibinfo {pages} {40} (\bibinfo {year} {1993})},\ \Eprint {https://arxiv.org/abs/gr-qc/9306008} {arXiv:gr-qc/9306008} \BibitemShut {NoStop}%
\bibitem [{\citenamefont {Joyce}(1997)}]{Joyce:1996cp}%
  \BibitemOpen
  \bibfield  {author} {\bibinfo {author} {\bibfnamefont {M.}~\bibnamefont {Joyce}},\ }\bibfield  {title} {\bibinfo {title} {{Electroweak Baryogenesis and the Expansion Rate of the Universe}},\ }\href {https://doi.org/10.1103/PhysRevD.55.1875} {\bibfield  {journal} {\bibinfo  {journal} {Phys. Rev. D}\ }\textbf {\bibinfo {volume} {55}},\ \bibinfo {pages} {1875} (\bibinfo {year} {1997})},\ \Eprint {https://arxiv.org/abs/hep-ph/9606223} {arXiv:hep-ph/9606223} \BibitemShut {NoStop}%
\bibitem [{\citenamefont {Bernal}\ \emph {et~al.}(2020)\citenamefont {Bernal}, \citenamefont {Ghoshal}, \citenamefont {Hajkarim},\ and\ \citenamefont {Lambiase}}]{Bernal:2020ywq}%
  \BibitemOpen
  \bibfield  {author} {\bibinfo {author} {\bibfnamefont {N.}~\bibnamefont {Bernal}}, \bibinfo {author} {\bibfnamefont {A.}~\bibnamefont {Ghoshal}}, \bibinfo {author} {\bibfnamefont {F.}~\bibnamefont {Hajkarim}},\ and\ \bibinfo {author} {\bibfnamefont {G.}~\bibnamefont {Lambiase}},\ }\bibfield  {title} {\bibinfo {title} {{Primordial Gravitational Wave Signals in Modified Cosmologies}},\ }\href {https://doi.org/10.1088/1475-7516/2020/11/051} {\bibfield  {journal} {\bibinfo  {journal} {JCAP}\ }\textbf {\bibinfo {volume} {11}},\ \bibinfo {pages} {051}},\ \Eprint {https://arxiv.org/abs/2008.04959} {arXiv:2008.04959 [gr-qc]} \BibitemShut {NoStop}%
\bibitem [{\citenamefont {Gouttenoire}\ \emph {et~al.}(2021)\citenamefont {Gouttenoire}, \citenamefont {Servant},\ and\ \citenamefont {Simakachorn}}]{Gouttenoire:2021jhk}%
  \BibitemOpen
  \bibfield  {author} {\bibinfo {author} {\bibfnamefont {Y.}~\bibnamefont {Gouttenoire}}, \bibinfo {author} {\bibfnamefont {G.}~\bibnamefont {Servant}},\ and\ \bibinfo {author} {\bibfnamefont {P.}~\bibnamefont {Simakachorn}},\ }\href@noop {} {\bibinfo {title} {{Kination cosmology from scalar fields and gravitational-wave signatures}}} (\bibinfo {year} {2021}),\ \Eprint {https://arxiv.org/abs/2111.01150} {arXiv:2111.01150 [hep-ph]} \BibitemShut {NoStop}%
\bibitem [{\citenamefont {Garcia}\ and\ \citenamefont {Pierre}(2024)}]{Garcia:2024zir}%
  \BibitemOpen
  \bibfield  {author} {\bibinfo {author} {\bibfnamefont {M.~A.~G.}\ \bibnamefont {Garcia}}\ and\ \bibinfo {author} {\bibfnamefont {M.}~\bibnamefont {Pierre}},\ }\bibfield  {title} {\bibinfo {title} {{Gravitational wave signatures of post-fragmentation reheating}},\ }\href {https://doi.org/10.1088/1475-7516/2024/09/054} {\bibfield  {journal} {\bibinfo  {journal} {JCAP}\ }\textbf {\bibinfo {volume} {09}},\ \bibinfo {pages} {054}},\ \Eprint {https://arxiv.org/abs/2404.16932} {arXiv:2404.16932 [hep-ph]} \BibitemShut {NoStop}%
\bibitem [{\citenamefont {Ghoshal}\ \emph {et~al.}(2025)\citenamefont {Ghoshal}, \citenamefont {Okada},\ and\ \citenamefont {Paul}}]{Ghoshal:2025emq}%
  \BibitemOpen
  \bibfield  {author} {\bibinfo {author} {\bibfnamefont {A.}~\bibnamefont {Ghoshal}}, \bibinfo {author} {\bibfnamefont {N.}~\bibnamefont {Okada}},\ and\ \bibinfo {author} {\bibfnamefont {A.}~\bibnamefont {Paul}},\ }\bibfield  {title} {\bibinfo {title} {{Kination-like Era Driven by the Effective Inflaton/Higgs Potential}},\ }\href@noop {} {\  (\bibinfo {year} {2025})},\ \Eprint {https://arxiv.org/abs/2505.08786} {arXiv:2505.08786 [astro-ph.CO]} \BibitemShut {NoStop}%
\bibitem [{\citenamefont {Vilenkin}(1981)}]{Vilenkin:1981bx}%
  \BibitemOpen
  \bibfield  {author} {\bibinfo {author} {\bibfnamefont {A.}~\bibnamefont {Vilenkin}},\ }\bibfield  {title} {\bibinfo {title} {{Gravitational radiation from cosmic strings}},\ }\href {https://doi.org/10.1016/0370-2693(81)91144-8} {\bibfield  {journal} {\bibinfo  {journal} {Phys. Lett. B}\ }\textbf {\bibinfo {volume} {107}},\ \bibinfo {pages} {47} (\bibinfo {year} {1981})}\BibitemShut {NoStop}%
\bibitem [{\citenamefont {Vachaspati}\ and\ \citenamefont {Vilenkin}(1985)}]{Vachaspati:1984gt}%
  \BibitemOpen
  \bibfield  {author} {\bibinfo {author} {\bibfnamefont {T.}~\bibnamefont {Vachaspati}}\ and\ \bibinfo {author} {\bibfnamefont {A.}~\bibnamefont {Vilenkin}},\ }\bibfield  {title} {\bibinfo {title} {{Gravitational Radiation from Cosmic Strings}},\ }\href {https://doi.org/10.1103/PhysRevD.31.3052} {\bibfield  {journal} {\bibinfo  {journal} {Phys. Rev. D}\ }\textbf {\bibinfo {volume} {31}},\ \bibinfo {pages} {3052} (\bibinfo {year} {1985})}\BibitemShut {NoStop}%
\bibitem [{\citenamefont {Cui}\ \emph {et~al.}(2018)\citenamefont {Cui}, \citenamefont {Lewicki}, \citenamefont {Morrissey},\ and\ \citenamefont {Wells}}]{Cui:2017ufi}%
  \BibitemOpen
  \bibfield  {author} {\bibinfo {author} {\bibfnamefont {Y.}~\bibnamefont {Cui}}, \bibinfo {author} {\bibfnamefont {M.}~\bibnamefont {Lewicki}}, \bibinfo {author} {\bibfnamefont {D.~E.}\ \bibnamefont {Morrissey}},\ and\ \bibinfo {author} {\bibfnamefont {J.~D.}\ \bibnamefont {Wells}},\ }\bibfield  {title} {\bibinfo {title} {{Cosmic Archaeology with Gravitational Waves from Cosmic Strings}},\ }\href {https://doi.org/10.1103/PhysRevD.97.123505} {\bibfield  {journal} {\bibinfo  {journal} {Phys. Rev. D}\ }\textbf {\bibinfo {volume} {97}},\ \bibinfo {pages} {123505} (\bibinfo {year} {2018})},\ \Eprint {https://arxiv.org/abs/1711.03104} {arXiv:1711.03104 [hep-ph]} \BibitemShut {NoStop}%
\bibitem [{\citenamefont {Cui}\ \emph {et~al.}(2019)\citenamefont {Cui}, \citenamefont {Lewicki}, \citenamefont {Morrissey},\ and\ \citenamefont {Wells}}]{Cui:2018rwi}%
  \BibitemOpen
  \bibfield  {author} {\bibinfo {author} {\bibfnamefont {Y.}~\bibnamefont {Cui}}, \bibinfo {author} {\bibfnamefont {M.}~\bibnamefont {Lewicki}}, \bibinfo {author} {\bibfnamefont {D.~E.}\ \bibnamefont {Morrissey}},\ and\ \bibinfo {author} {\bibfnamefont {J.~D.}\ \bibnamefont {Wells}},\ }\bibfield  {title} {\bibinfo {title} {{Probing the pre-BBN universe with gravitational waves from cosmic strings}},\ }\href {https://doi.org/10.1007/JHEP01(2019)081} {\bibfield  {journal} {\bibinfo  {journal} {JHEP}\ }\textbf {\bibinfo {volume} {01}},\ \bibinfo {pages} {081}},\ \Eprint {https://arxiv.org/abs/1808.08968} {arXiv:1808.08968 [hep-ph]} \BibitemShut {NoStop}%
\bibitem [{\citenamefont {Gouttenoire}\ \emph {et~al.}(2020)\citenamefont {Gouttenoire}, \citenamefont {Servant},\ and\ \citenamefont {Simakachorn}}]{Gouttenoire:2019kij}%
  \BibitemOpen
  \bibfield  {author} {\bibinfo {author} {\bibfnamefont {Y.}~\bibnamefont {Gouttenoire}}, \bibinfo {author} {\bibfnamefont {G.}~\bibnamefont {Servant}},\ and\ \bibinfo {author} {\bibfnamefont {P.}~\bibnamefont {Simakachorn}},\ }\bibfield  {title} {\bibinfo {title} {{Beyond the Standard Models with Cosmic Strings}},\ }\href {https://doi.org/10.1088/1475-7516/2020/07/032} {\bibfield  {journal} {\bibinfo  {journal} {JCAP}\ }\textbf {\bibinfo {volume} {07}},\ \bibinfo {pages} {032}},\ \Eprint {https://arxiv.org/abs/1912.02569} {arXiv:1912.02569 [hep-ph]} \BibitemShut {NoStop}%
\bibitem [{\citenamefont {Guedes}\ \emph {et~al.}(2018)\citenamefont {Guedes}, \citenamefont {Avelino},\ and\ \citenamefont {Sousa}}]{Guedes:2018afo}%
  \BibitemOpen
  \bibfield  {author} {\bibinfo {author} {\bibfnamefont {G.~S.~F.}\ \bibnamefont {Guedes}}, \bibinfo {author} {\bibfnamefont {P.~P.}\ \bibnamefont {Avelino}},\ and\ \bibinfo {author} {\bibfnamefont {L.}~\bibnamefont {Sousa}},\ }\bibfield  {title} {\bibinfo {title} {{Signature of inflation in the stochastic gravitational wave background generated by cosmic string networks}},\ }\href {https://doi.org/10.1103/PhysRevD.98.123505} {\bibfield  {journal} {\bibinfo  {journal} {Phys. Rev. D}\ }\textbf {\bibinfo {volume} {98}},\ \bibinfo {pages} {123505} (\bibinfo {year} {2018})},\ \Eprint {https://arxiv.org/abs/1809.10802} {arXiv:1809.10802 [astro-ph.CO]} \BibitemShut {NoStop}%
\bibitem [{\citenamefont {Samanta}\ and\ \citenamefont {Datta}(2021)}]{Samanta:2021zzk}%
  \BibitemOpen
  \bibfield  {author} {\bibinfo {author} {\bibfnamefont {R.}~\bibnamefont {Samanta}}\ and\ \bibinfo {author} {\bibfnamefont {S.}~\bibnamefont {Datta}},\ }\bibfield  {title} {\bibinfo {title} {{Probing leptogenesis and pre-BBN universe with gravitational waves spectral shapes}},\ }\href {https://doi.org/10.1007/JHEP11(2021)017} {\bibfield  {journal} {\bibinfo  {journal} {JHEP}\ }\textbf {\bibinfo {volume} {11}},\ \bibinfo {pages} {017}},\ \Eprint {https://arxiv.org/abs/2108.08359} {arXiv:2108.08359 [hep-ph]} \BibitemShut {NoStop}%
\bibitem [{\citenamefont {Caprini}\ \emph {et~al.}(2019)\citenamefont {Caprini}, \citenamefont {Figueroa}, \citenamefont {Flauger}, \citenamefont {Nardini}, \citenamefont {Peloso}, \citenamefont {Pieroni}, \citenamefont {Ricciardone},\ and\ \citenamefont {Tasinato}}]{Caprini:2019pxz}%
  \BibitemOpen
  \bibfield  {author} {\bibinfo {author} {\bibfnamefont {C.}~\bibnamefont {Caprini}}, \bibinfo {author} {\bibfnamefont {D.~G.}\ \bibnamefont {Figueroa}}, \bibinfo {author} {\bibfnamefont {R.}~\bibnamefont {Flauger}}, \bibinfo {author} {\bibfnamefont {G.}~\bibnamefont {Nardini}}, \bibinfo {author} {\bibfnamefont {M.}~\bibnamefont {Peloso}}, \bibinfo {author} {\bibfnamefont {M.}~\bibnamefont {Pieroni}}, \bibinfo {author} {\bibfnamefont {A.}~\bibnamefont {Ricciardone}},\ and\ \bibinfo {author} {\bibfnamefont {G.}~\bibnamefont {Tasinato}},\ }\bibfield  {title} {\bibinfo {title} {{Reconstructing the spectral shape of a stochastic gravitational wave background with LISA}},\ }\href {https://doi.org/10.1088/1475-7516/2019/11/017} {\bibfield  {journal} {\bibinfo  {journal} {JCAP}\ }\textbf {\bibinfo {volume} {11}},\ \bibinfo {pages} {017}},\ \Eprint {https://arxiv.org/abs/1906.09244} {arXiv:1906.09244 [astro-ph.CO]} \BibitemShut {NoStop}%
\bibitem [{\citenamefont {Flauger}\ \emph {et~al.}(2021)\citenamefont {Flauger}, \citenamefont {Karnesis}, \citenamefont {Nardini}, \citenamefont {Pieroni}, \citenamefont {Ricciardone},\ and\ \citenamefont {Torrado}}]{Flauger:2020qyi}%
  \BibitemOpen
  \bibfield  {author} {\bibinfo {author} {\bibfnamefont {R.}~\bibnamefont {Flauger}}, \bibinfo {author} {\bibfnamefont {N.}~\bibnamefont {Karnesis}}, \bibinfo {author} {\bibfnamefont {G.}~\bibnamefont {Nardini}}, \bibinfo {author} {\bibfnamefont {M.}~\bibnamefont {Pieroni}}, \bibinfo {author} {\bibfnamefont {A.}~\bibnamefont {Ricciardone}},\ and\ \bibinfo {author} {\bibfnamefont {J.}~\bibnamefont {Torrado}},\ }\bibfield  {title} {\bibinfo {title} {{Improved reconstruction of a stochastic gravitational wave background with LISA}},\ }\href {https://doi.org/10.1088/1475-7516/2021/01/059} {\bibfield  {journal} {\bibinfo  {journal} {JCAP}\ }\textbf {\bibinfo {volume} {01}},\ \bibinfo {pages} {059}},\ \Eprint {https://arxiv.org/abs/2009.11845} {arXiv:2009.11845 [astro-ph.CO]} \BibitemShut {NoStop}%
\bibitem [{\citenamefont {Caprini}\ \emph {et~al.}(2024)\citenamefont {Caprini}, \citenamefont {Jinno}, \citenamefont {Lewicki}, \citenamefont {Madge}, \citenamefont {Merchand}, \citenamefont {Nardini}, \citenamefont {Pieroni}, \citenamefont {Roper~Pol},\ and\ \citenamefont {Vaskonen}}]{Caprini:2024hue}%
  \BibitemOpen
  \bibfield  {author} {\bibinfo {author} {\bibfnamefont {C.}~\bibnamefont {Caprini}}, \bibinfo {author} {\bibfnamefont {R.}~\bibnamefont {Jinno}}, \bibinfo {author} {\bibfnamefont {M.}~\bibnamefont {Lewicki}}, \bibinfo {author} {\bibfnamefont {E.}~\bibnamefont {Madge}}, \bibinfo {author} {\bibfnamefont {M.}~\bibnamefont {Merchand}}, \bibinfo {author} {\bibfnamefont {G.}~\bibnamefont {Nardini}}, \bibinfo {author} {\bibfnamefont {M.}~\bibnamefont {Pieroni}}, \bibinfo {author} {\bibfnamefont {A.}~\bibnamefont {Roper~Pol}},\ and\ \bibinfo {author} {\bibfnamefont {V.}~\bibnamefont {Vaskonen}} (\bibinfo {collaboration} {LISA Cosmology Working Group}),\ }\bibfield  {title} {\bibinfo {title} {{Gravitational waves from first-order phase transitions in LISA: reconstruction pipeline and physics interpretation}},\ }\href {https://doi.org/10.1088/1475-7516/2024/10/020} {\bibfield  {journal} {\bibinfo  {journal} {JCAP}\ }\textbf {\bibinfo {volume} {10}},\ \bibinfo {pages} {020}},\ \Eprint {https://arxiv.org/abs/2403.03723}
  {arXiv:2403.03723 [astro-ph.CO]} \BibitemShut {NoStop}%
\bibitem [{\citenamefont {Gammal}\ \emph {et~al.}(2025)\citenamefont {Gammal} \emph {et~al.}}]{LISACosmologyWorkingGroup:2025vdz}%
  \BibitemOpen
  \bibfield  {author} {\bibinfo {author} {\bibfnamefont {J.~E.}\ \bibnamefont {Gammal}} \emph {et~al.} (\bibinfo {collaboration} {LISA Cosmology Working Group}),\ }\bibfield  {title} {\bibinfo {title} {{Reconstructing primordial curvature perturbations via scalar-induced gravitational waves with LISA}},\ }\href {https://doi.org/10.1088/1475-7516/2025/05/062} {\bibfield  {journal} {\bibinfo  {journal} {JCAP}\ }\textbf {\bibinfo {volume} {05}},\ \bibinfo {pages} {062}},\ \Eprint {https://arxiv.org/abs/2501.11320} {arXiv:2501.11320 [astro-ph.CO]} \BibitemShut {NoStop}%
\bibitem [{\citenamefont {Amaro-Seoane}\ \emph {et~al.}(2017)\citenamefont {Amaro-Seoane} \emph {et~al.}}]{lisa}%
  \BibitemOpen
  \bibfield  {author} {\bibinfo {author} {\bibfnamefont {P.}~\bibnamefont {Amaro-Seoane}} \emph {et~al.} (\bibinfo {collaboration} {LISA}),\ }\bibfield  {title} {\bibinfo {title} {{Laser Interferometer Space Antenna}},\ }\href@noop {} {\  (\bibinfo {year} {2017})},\ \Eprint {https://arxiv.org/abs/1702.00786} {arXiv:1702.00786 [astro-ph.IM]} \BibitemShut {NoStop}%
\bibitem [{\citenamefont {Armano}\ \emph {et~al.}(2018)\citenamefont {Armano} \emph {et~al.}}]{Armano:2018kix}%
  \BibitemOpen
  \bibfield  {author} {\bibinfo {author} {\bibfnamefont {M.}~\bibnamefont {Armano}} \emph {et~al.},\ }\bibfield  {title} {\bibinfo {title} {{Beyond the Required LISA Free-Fall Performance: New LISA Pathfinder Results down to 20 $\mu$Hz}},\ }\href {https://doi.org/10.1103/PhysRevLett.120.061101} {\bibfield  {journal} {\bibinfo  {journal} {Phys. Rev. Lett.}\ }\textbf {\bibinfo {volume} {120}},\ \bibinfo {pages} {061101} (\bibinfo {year} {2018})}\BibitemShut {NoStop}%
\bibitem [{\citenamefont {Dimitriou}\ \emph {et~al.}(2026)\citenamefont {Dimitriou}, \citenamefont {Figueroa}, \citenamefont {Simakachorn},\ and\ \citenamefont {Zaldivar}}]{Dimitriou:2025bvq}%
  \BibitemOpen
  \bibfield  {author} {\bibinfo {author} {\bibfnamefont {A.}~\bibnamefont {Dimitriou}}, \bibinfo {author} {\bibfnamefont {D.~G.}\ \bibnamefont {Figueroa}}, \bibinfo {author} {\bibfnamefont {P.}~\bibnamefont {Simakachorn}},\ and\ \bibinfo {author} {\bibfnamefont {B.}~\bibnamefont {Zaldivar}},\ }\bibfield  {title} {\bibinfo {title} {{Cosmic string gravitational wave backgrounds at LISA: I. Signal survey, template reconstruction, and model comparison}},\ }\href {https://doi.org/10.1088/1475-7516/2026/05/037} {\bibfield  {journal} {\bibinfo  {journal} {JCAP}\ }\textbf {\bibinfo {volume} {05}},\ \bibinfo {pages} {037}},\ \Eprint {https://arxiv.org/abs/2508.05395} {arXiv:2508.05395 [astro-ph.CO]} \BibitemShut {NoStop}%
\bibitem [{\citenamefont {Sathyaprakash}\ \emph {et~al.}(2012)\citenamefont {Sathyaprakash} \emph {et~al.}}]{et}%
  \BibitemOpen
  \bibfield  {author} {\bibinfo {author} {\bibfnamefont {B.}~\bibnamefont {Sathyaprakash}} \emph {et~al.},\ }\bibfield  {title} {\bibinfo {title} {{Scientific Objectives of Einstein Telescope}},\ }\href {https://doi.org/10.1088/0264-9381/29/12/124013} {\bibfield  {journal} {\bibinfo  {journal} {Class. Quant. Grav.}\ }\textbf {\bibinfo {volume} {29}},\ \bibinfo {pages} {124013} (\bibinfo {year} {2012})},\ \bibinfo {note} {[Erratum: Class.Quant.Grav. 30, 079501 (2013)]},\ \Eprint {https://arxiv.org/abs/1206.0331} {arXiv:1206.0331 [gr-qc]} \BibitemShut {NoStop}%
\bibitem [{\citenamefont {Abac}\ \emph {et~al.}(2026{\natexlab{a}})\citenamefont {Abac} \emph {et~al.}}]{ET:2025xjr}%
  \BibitemOpen
  \bibfield  {author} {\bibinfo {author} {\bibfnamefont {A.}~\bibnamefont {Abac}} \emph {et~al.} (\bibinfo {collaboration} {ET}),\ }\bibfield  {title} {\bibinfo {title} {{The Science of the Einstein Telescope}},\ }\href {https://doi.org/10.1088/1475-7516/2026/03/081} {\bibfield  {journal} {\bibinfo  {journal} {JCAP}\ }\textbf {\bibinfo {volume} {03}},\ \bibinfo {pages} {081}},\ \Eprint {https://arxiv.org/abs/2503.12263} {arXiv:2503.12263 [gr-qc]} \BibitemShut {NoStop}%
\bibitem [{\citenamefont {Marriott-Best}\ \emph {et~al.}(2025)\citenamefont {Marriott-Best}, \citenamefont {Chowdhury}, \citenamefont {Ghoshal},\ and\ \citenamefont {Tasinato}}]{Marriott-Best:2024anh}%
  \BibitemOpen
  \bibfield  {author} {\bibinfo {author} {\bibfnamefont {A.}~\bibnamefont {Marriott-Best}}, \bibinfo {author} {\bibfnamefont {D.}~\bibnamefont {Chowdhury}}, \bibinfo {author} {\bibfnamefont {A.}~\bibnamefont {Ghoshal}},\ and\ \bibinfo {author} {\bibfnamefont {G.}~\bibnamefont {Tasinato}},\ }\bibfield  {title} {\bibinfo {title} {{Exploring cosmological gravitational wave backgrounds through the synergy of LISA and the Einstein Telescope}},\ }\href {https://doi.org/10.1103/PhysRevD.111.103001} {\bibfield  {journal} {\bibinfo  {journal} {Phys. Rev. D}\ }\textbf {\bibinfo {volume} {111}},\ \bibinfo {pages} {103001} (\bibinfo {year} {2025})},\ \Eprint {https://arxiv.org/abs/2409.02886} {arXiv:2409.02886 [astro-ph.CO]} \BibitemShut {NoStop}%
\bibitem [{\citenamefont {Blanco-Pillado}\ \emph {et~al.}(2014)\citenamefont {Blanco-Pillado}, \citenamefont {Olum},\ and\ \citenamefont {Shlaer}}]{Blanco-Pillado:2013qja}%
  \BibitemOpen
  \bibfield  {author} {\bibinfo {author} {\bibfnamefont {J.~J.}\ \bibnamefont {Blanco-Pillado}}, \bibinfo {author} {\bibfnamefont {K.~D.}\ \bibnamefont {Olum}},\ and\ \bibinfo {author} {\bibfnamefont {B.}~\bibnamefont {Shlaer}},\ }\bibfield  {title} {\bibinfo {title} {{The number of cosmic string loops}},\ }\href {https://doi.org/10.1103/PhysRevD.89.023512} {\bibfield  {journal} {\bibinfo  {journal} {Phys. Rev. D}\ }\textbf {\bibinfo {volume} {89}},\ \bibinfo {pages} {023512} (\bibinfo {year} {2014})},\ \Eprint {https://arxiv.org/abs/1309.6637} {arXiv:1309.6637 [astro-ph.CO]} \BibitemShut {NoStop}%
\bibitem [{\citenamefont {Blanco-Pillado}\ and\ \citenamefont {Olum}(2017)}]{Blanco-Pillado:2017oxo}%
  \BibitemOpen
  \bibfield  {author} {\bibinfo {author} {\bibfnamefont {J.~J.}\ \bibnamefont {Blanco-Pillado}}\ and\ \bibinfo {author} {\bibfnamefont {K.~D.}\ \bibnamefont {Olum}},\ }\bibfield  {title} {\bibinfo {title} {{Stochastic gravitational wave background from smoothed cosmic string loops}},\ }\href {https://doi.org/10.1103/PhysRevD.96.104046} {\bibfield  {journal} {\bibinfo  {journal} {Phys. Rev. D}\ }\textbf {\bibinfo {volume} {96}},\ \bibinfo {pages} {104046} (\bibinfo {year} {2017})},\ \Eprint {https://arxiv.org/abs/1709.02693} {arXiv:1709.02693 [astro-ph.CO]} \BibitemShut {NoStop}%
\bibitem [{\citenamefont {Damour}\ and\ \citenamefont {Vilenkin}(2001)}]{Damour:2001bk}%
  \BibitemOpen
  \bibfield  {author} {\bibinfo {author} {\bibfnamefont {T.}~\bibnamefont {Damour}}\ and\ \bibinfo {author} {\bibfnamefont {A.}~\bibnamefont {Vilenkin}},\ }\bibfield  {title} {\bibinfo {title} {{Gravitational wave bursts from cusps and kinks on cosmic strings}},\ }\href {https://doi.org/10.1103/PhysRevD.64.064008} {\bibfield  {journal} {\bibinfo  {journal} {Phys. Rev. D}\ }\textbf {\bibinfo {volume} {64}},\ \bibinfo {pages} {064008} (\bibinfo {year} {2001})},\ \Eprint {https://arxiv.org/abs/gr-qc/0104026} {arXiv:gr-qc/0104026} \BibitemShut {NoStop}%
\bibitem [{\citenamefont {Martins}\ and\ \citenamefont {Shellard}(1996)}]{Martins:1996jp}%
  \BibitemOpen
  \bibfield  {author} {\bibinfo {author} {\bibfnamefont {C.~J. A.~P.}\ \bibnamefont {Martins}}\ and\ \bibinfo {author} {\bibfnamefont {E.~P.~S.}\ \bibnamefont {Shellard}},\ }\bibfield  {title} {\bibinfo {title} {{Quantitative string evolution}},\ }\href {https://doi.org/10.1103/PhysRevD.54.2535} {\bibfield  {journal} {\bibinfo  {journal} {Phys. Rev. D}\ }\textbf {\bibinfo {volume} {54}},\ \bibinfo {pages} {2535} (\bibinfo {year} {1996})},\ \Eprint {https://arxiv.org/abs/hep-ph/9602271} {arXiv:hep-ph/9602271} \BibitemShut {NoStop}%
\bibitem [{\citenamefont {Martins}\ and\ \citenamefont {Shellard}(2002)}]{Martins:2000cs}%
  \BibitemOpen
  \bibfield  {author} {\bibinfo {author} {\bibfnamefont {C.~J. A.~P.}\ \bibnamefont {Martins}}\ and\ \bibinfo {author} {\bibfnamefont {E.~P.~S.}\ \bibnamefont {Shellard}},\ }\bibfield  {title} {\bibinfo {title} {{Extending the velocity dependent one scale string evolution model}},\ }\href {https://doi.org/10.1103/PhysRevD.65.043514} {\bibfield  {journal} {\bibinfo  {journal} {Phys. Rev. D}\ }\textbf {\bibinfo {volume} {65}},\ \bibinfo {pages} {043514} (\bibinfo {year} {2002})},\ \Eprint {https://arxiv.org/abs/hep-ph/0003298} {arXiv:hep-ph/0003298} \BibitemShut {NoStop}%
\bibitem [{\citenamefont {Sousa}\ and\ \citenamefont {Avelino}(2013)}]{Sousa:2013aaa}%
  \BibitemOpen
  \bibfield  {author} {\bibinfo {author} {\bibfnamefont {L.}~\bibnamefont {Sousa}}\ and\ \bibinfo {author} {\bibfnamefont {P.~P.}\ \bibnamefont {Avelino}},\ }\bibfield  {title} {\bibinfo {title} {{Stochastic Gravitational Wave Background generated by Cosmic String Networks: Velocity-Dependent One-Scale model versus Scale-Invariant Evolution}},\ }\href {https://doi.org/10.1103/PhysRevD.88.023516} {\bibfield  {journal} {\bibinfo  {journal} {Phys. Rev. D}\ }\textbf {\bibinfo {volume} {88}},\ \bibinfo {pages} {023516} (\bibinfo {year} {2013})},\ \Eprint {https://arxiv.org/abs/1304.2445} {arXiv:1304.2445 [astro-ph.CO]} \BibitemShut {NoStop}%
\bibitem [{\citenamefont {Auclair}\ \emph {et~al.}(2020{\natexlab{a}})\citenamefont {Auclair} \emph {et~al.}}]{Auclair:2019wcv}%
  \BibitemOpen
  \bibfield  {author} {\bibinfo {author} {\bibfnamefont {P.}~\bibnamefont {Auclair}} \emph {et~al.},\ }\bibfield  {title} {\bibinfo {title} {{Probing the gravitational wave background from cosmic strings with LISA}},\ }\href {https://doi.org/10.1088/1475-7516/2020/04/034} {\bibfield  {journal} {\bibinfo  {journal} {JCAP}\ }\textbf {\bibinfo {volume} {04}},\ \bibinfo {pages} {034}},\ \Eprint {https://arxiv.org/abs/1909.00819} {arXiv:1909.00819 [astro-ph.CO]} \BibitemShut {NoStop}%
\bibitem [{\citenamefont {Sousa}\ \emph {et~al.}(2020)\citenamefont {Sousa}, \citenamefont {Avelino},\ and\ \citenamefont {Guedes}}]{Sousa:2020sxs}%
  \BibitemOpen
  \bibfield  {author} {\bibinfo {author} {\bibfnamefont {L.}~\bibnamefont {Sousa}}, \bibinfo {author} {\bibfnamefont {P.~P.}\ \bibnamefont {Avelino}},\ and\ \bibinfo {author} {\bibfnamefont {G.~S.~F.}\ \bibnamefont {Guedes}},\ }\bibfield  {title} {\bibinfo {title} {{Full analytical approximation to the stochastic gravitational wave background generated by cosmic string networks}},\ }\href {https://doi.org/10.1103/PhysRevD.101.103508} {\bibfield  {journal} {\bibinfo  {journal} {Phys. Rev. D}\ }\textbf {\bibinfo {volume} {101}},\ \bibinfo {pages} {103508} (\bibinfo {year} {2020})},\ \Eprint {https://arxiv.org/abs/2002.01079} {arXiv:2002.01079 [astro-ph.CO]} \BibitemShut {NoStop}%
\bibitem [{\citenamefont {Matsunami}\ \emph {et~al.}(2019)\citenamefont {Matsunami}, \citenamefont {Pogosian}, \citenamefont {Saurabh},\ and\ \citenamefont {Vachaspati}}]{Matsunami:2019fss}%
  \BibitemOpen
  \bibfield  {author} {\bibinfo {author} {\bibfnamefont {D.}~\bibnamefont {Matsunami}}, \bibinfo {author} {\bibfnamefont {L.}~\bibnamefont {Pogosian}}, \bibinfo {author} {\bibfnamefont {A.}~\bibnamefont {Saurabh}},\ and\ \bibinfo {author} {\bibfnamefont {T.}~\bibnamefont {Vachaspati}},\ }\bibfield  {title} {\bibinfo {title} {{Decay of Cosmic String Loops Due to Particle Radiation}},\ }\href {https://doi.org/10.1103/PhysRevLett.122.201301} {\bibfield  {journal} {\bibinfo  {journal} {Phys. Rev. Lett.}\ }\textbf {\bibinfo {volume} {122}},\ \bibinfo {pages} {201301} (\bibinfo {year} {2019})},\ \Eprint {https://arxiv.org/abs/1903.05102} {arXiv:1903.05102 [hep-ph]} \BibitemShut {NoStop}%
\bibitem [{\citenamefont {Auclair}\ \emph {et~al.}(2020{\natexlab{b}})\citenamefont {Auclair}, \citenamefont {Steer},\ and\ \citenamefont {Vachaspati}}]{Auclair:2019jip}%
  \BibitemOpen
  \bibfield  {author} {\bibinfo {author} {\bibfnamefont {P.}~\bibnamefont {Auclair}}, \bibinfo {author} {\bibfnamefont {D.~A.}\ \bibnamefont {Steer}},\ and\ \bibinfo {author} {\bibfnamefont {T.}~\bibnamefont {Vachaspati}},\ }\bibfield  {title} {\bibinfo {title} {{Particle emission and gravitational radiation from cosmic strings: observational constraints}},\ }\href {https://doi.org/10.1103/PhysRevD.101.083511} {\bibfield  {journal} {\bibinfo  {journal} {Phys. Rev. D}\ }\textbf {\bibinfo {volume} {101}},\ \bibinfo {pages} {083511} (\bibinfo {year} {2020}{\natexlab{b}})},\ \Eprint {https://arxiv.org/abs/1911.12066} {arXiv:1911.12066 [hep-ph]} \BibitemShut {NoStop}%
\bibitem [{\citenamefont {Peimbert}\ \emph {et~al.}(2016)\citenamefont {Peimbert}, \citenamefont {Peimbert},\ and\ \citenamefont {Luridiana}}]{Peimbert:2016bdg}%
  \BibitemOpen
  \bibfield  {author} {\bibinfo {author} {\bibfnamefont {A.}~\bibnamefont {Peimbert}}, \bibinfo {author} {\bibfnamefont {M.}~\bibnamefont {Peimbert}},\ and\ \bibinfo {author} {\bibfnamefont {V.}~\bibnamefont {Luridiana}},\ }\bibfield  {title} {\bibinfo {title} {{The primordial helium abundance and the number of neutrino families}},\ }\href@noop {} {\bibfield  {journal} {\bibinfo  {journal} {Rev. Mex. Astron. Astrofis.}\ }\textbf {\bibinfo {volume} {52}},\ \bibinfo {pages} {419} (\bibinfo {year} {2016})},\ \Eprint {https://arxiv.org/abs/1608.02062} {arXiv:1608.02062 [astro-ph.CO]} \BibitemShut {NoStop}%
\bibitem [{\citenamefont {Tinto}\ and\ \citenamefont {Dhurandhar}(2005)}]{Tinto:2004wu}%
  \BibitemOpen
  \bibfield  {author} {\bibinfo {author} {\bibfnamefont {M.}~\bibnamefont {Tinto}}\ and\ \bibinfo {author} {\bibfnamefont {S.~V.}\ \bibnamefont {Dhurandhar}},\ }\bibfield  {title} {\bibinfo {title} {{TIME DELAY}},\ }\href {https://doi.org/10.12942/lrr-2005-4} {\bibfield  {journal} {\bibinfo  {journal} {Living Rev. Rel.}\ }\textbf {\bibinfo {volume} {8}},\ \bibinfo {pages} {4} (\bibinfo {year} {2005})},\ \Eprint {https://arxiv.org/abs/gr-qc/0409034} {arXiv:gr-qc/0409034} \BibitemShut {NoStop}%
\bibitem [{\citenamefont {McNamara}\ \emph {et~al.}(2008)\citenamefont {McNamara}, \citenamefont {Vitale},\ and\ \citenamefont {Danzmann}}]{McNamara:2008zz}%
  \BibitemOpen
  \bibfield  {author} {\bibinfo {author} {\bibfnamefont {P.}~\bibnamefont {McNamara}}, \bibinfo {author} {\bibfnamefont {S.}~\bibnamefont {Vitale}},\ and\ \bibinfo {author} {\bibfnamefont {K.}~\bibnamefont {Danzmann}} (\bibinfo {collaboration} {LISA}),\ }\bibfield  {title} {\bibinfo {title} {{LISA Pathfinder}},\ }\href {https://doi.org/10.1088/0264-9381/25/11/114034} {\bibfield  {journal} {\bibinfo  {journal} {Class. Quant. Grav.}\ }\textbf {\bibinfo {volume} {25}},\ \bibinfo {pages} {114034} (\bibinfo {year} {2008})}\BibitemShut {NoStop}%
\bibitem [{\citenamefont {Datta}\ and\ \citenamefont {Samanta}(2026{\natexlab{a}})}]{Datta:2026fav}%
  \BibitemOpen
  \bibfield  {author} {\bibinfo {author} {\bibfnamefont {S.}~\bibnamefont {Datta}}\ and\ \bibinfo {author} {\bibfnamefont {R.}~\bibnamefont {Samanta}},\ }\bibfield  {title} {\bibinfo {title} {{PTA-Compatible Domain Walls at LISA and Taiji: Bayesian Reconstruction and Multiband Inference}},\ }\href@noop {} {\  (\bibinfo {year} {2026}{\natexlab{a}})},\ \Eprint {https://arxiv.org/abs/2606.09713} {arXiv:2606.09713 [hep-ph]} \BibitemShut {NoStop}%
\bibitem [{\citenamefont {Datta}\ and\ \citenamefont {Samanta}(2026{\natexlab{b}})}]{Datta:2026ffs}%
  \BibitemOpen
  \bibfield  {author} {\bibinfo {author} {\bibfnamefont {S.}~\bibnamefont {Datta}}\ and\ \bibinfo {author} {\bibfnamefont {R.}~\bibnamefont {Samanta}},\ }\bibfield  {title} {\bibinfo {title} {{Mapping Domain-Wall Bayesian Reconstruction with LISA}},\ }\href {https://doi.org/1} {\  (\bibinfo {year} {2026}{\natexlab{b}})},\ \Eprint {https://arxiv.org/abs/2606.15387} {arXiv:2606.15387 [astro-ph.HE]} \BibitemShut {NoStop}%
\bibitem [{\citenamefont {Datta}\ and\ \citenamefont {Samanta}(2026{\natexlab{c}})}]{Datta:2026hka}%
  \BibitemOpen
  \bibfield  {author} {\bibinfo {author} {\bibfnamefont {S.}~\bibnamefont {Datta}}\ and\ \bibinfo {author} {\bibfnamefont {R.}~\bibnamefont {Samanta}},\ }\bibfield  {title} {\bibinfo {title} {{LISA Reconstruction Landscape for Metastable Cosmic Strings}},\ }\href@noop {} {\  (\bibinfo {year} {2026}{\natexlab{c}})},\ \Eprint {https://arxiv.org/abs/2607.28592} {arXiv:2607.28592 [hep-ph]} \BibitemShut {NoStop}%
\bibitem [{\citenamefont {Datta}\ and\ \citenamefont {Samanta}(2026{\natexlab{d}})}]{Datta:2026udh}%
  \BibitemOpen
  \bibfield  {author} {\bibinfo {author} {\bibfnamefont {S.}~\bibnamefont {Datta}}\ and\ \bibinfo {author} {\bibfnamefont {R.}~\bibnamefont {Samanta}},\ }\bibfield  {title} {\bibinfo {title} {{Bayesian Forecasts on Cosmic Superstring Searches with LISA}},\ }\href@noop {} {\  (\bibinfo {year} {2026}{\natexlab{d}})},\ \Eprint {https://arxiv.org/abs/2608.19406} {arXiv:2608.19406 [hep-ph]} \BibitemShut {NoStop}%
\bibitem [{\citenamefont {Korol}\ \emph {et~al.}(2022)\citenamefont {Korol}, \citenamefont {Hallakoun}, \citenamefont {Toonen},\ and\ \citenamefont {Karnesis}}]{Korol:2021pun}%
  \BibitemOpen
  \bibfield  {author} {\bibinfo {author} {\bibfnamefont {V.}~\bibnamefont {Korol}}, \bibinfo {author} {\bibfnamefont {N.}~\bibnamefont {Hallakoun}}, \bibinfo {author} {\bibfnamefont {S.}~\bibnamefont {Toonen}},\ and\ \bibinfo {author} {\bibfnamefont {N.}~\bibnamefont {Karnesis}},\ }\bibfield  {title} {\bibinfo {title} {{Observationally driven Galactic double white dwarf population for LISA}},\ }\href {https://doi.org/10.1093/mnras/stac415} {\bibfield  {journal} {\bibinfo  {journal} {Mon. Not. Roy. Astron. Soc.}\ }\textbf {\bibinfo {volume} {511}},\ \bibinfo {pages} {5936} (\bibinfo {year} {2022})},\ \Eprint {https://arxiv.org/abs/2109.10972} {arXiv:2109.10972 [astro-ph.HE]} \BibitemShut {NoStop}%
\bibitem [{\citenamefont {Korol}\ \emph {et~al.}(2020)\citenamefont {Korol} \emph {et~al.}}]{Korol:2020lpq}%
  \BibitemOpen
  \bibfield  {author} {\bibinfo {author} {\bibfnamefont {V.}~\bibnamefont {Korol}} \emph {et~al.},\ }\bibfield  {title} {\bibinfo {title} {{Populations of double white dwarfs in Milky Way satellites and their detectability with LISA}},\ }\href {https://doi.org/10.1051/0004-6361/202037764} {\bibfield  {journal} {\bibinfo  {journal} {Astron. Astrophys.}\ }\textbf {\bibinfo {volume} {638}},\ \bibinfo {pages} {A153} (\bibinfo {year} {2020})},\ \Eprint {https://arxiv.org/abs/2002.10462} {arXiv:2002.10462 [astro-ph.GA]} \BibitemShut {NoStop}%
\bibitem [{\citenamefont {Liu}\ \emph {et~al.}(2023)\citenamefont {Liu}, \citenamefont {Ruan},\ and\ \citenamefont {Guo}}]{Liu:2023qap}%
  \BibitemOpen
  \bibfield  {author} {\bibinfo {author} {\bibfnamefont {C.}~\bibnamefont {Liu}}, \bibinfo {author} {\bibfnamefont {W.-H.}\ \bibnamefont {Ruan}},\ and\ \bibinfo {author} {\bibfnamefont {Z.-K.}\ \bibnamefont {Guo}},\ }\bibfield  {title} {\bibinfo {title} {{Confusion noise from Galactic binaries for Taiji}},\ }\href {https://doi.org/10.1103/PhysRevD.107.064021} {\bibfield  {journal} {\bibinfo  {journal} {Phys. Rev. D}\ }\textbf {\bibinfo {volume} {107}},\ \bibinfo {pages} {064021} (\bibinfo {year} {2023})},\ \Eprint {https://arxiv.org/abs/2301.02821} {arXiv:2301.02821 [astro-ph.IM]} \BibitemShut {NoStop}%
\bibitem [{\citenamefont {Chen}\ \emph {et~al.}(2024)\citenamefont {Chen}, \citenamefont {Huang}, \citenamefont {Liu}, \citenamefont {Liu}, \citenamefont {Liu}, \citenamefont {Wu}, \citenamefont {Wu}, \citenamefont {Yi},\ and\ \citenamefont {You}}]{Chen:2023zkb}%
  \BibitemOpen
  \bibfield  {author} {\bibinfo {author} {\bibfnamefont {Z.-C.}\ \bibnamefont {Chen}}, \bibinfo {author} {\bibfnamefont {Q.-G.}\ \bibnamefont {Huang}}, \bibinfo {author} {\bibfnamefont {C.}~\bibnamefont {Liu}}, \bibinfo {author} {\bibfnamefont {L.}~\bibnamefont {Liu}}, \bibinfo {author} {\bibfnamefont {X.-J.}\ \bibnamefont {Liu}}, \bibinfo {author} {\bibfnamefont {Y.}~\bibnamefont {Wu}}, \bibinfo {author} {\bibfnamefont {Y.-M.}\ \bibnamefont {Wu}}, \bibinfo {author} {\bibfnamefont {Z.}~\bibnamefont {Yi}},\ and\ \bibinfo {author} {\bibfnamefont {Z.-Q.}\ \bibnamefont {You}},\ }\bibfield  {title} {\bibinfo {title} {{Prospects for Taiji to detect a gravitational-wave background from cosmic strings}},\ }\href {https://doi.org/10.1088/1475-7516/2024/03/022} {\bibfield  {journal} {\bibinfo  {journal} {JCAP}\ }\textbf {\bibinfo {volume} {03}},\ \bibinfo {pages} {022}},\ \Eprint {https://arxiv.org/abs/2310.00411} {arXiv:2310.00411 [astro-ph.IM]} \BibitemShut {NoStop}%
\bibitem [{\citenamefont {Phinney}(2001)}]{Phinney:2001di}%
  \BibitemOpen
  \bibfield  {author} {\bibinfo {author} {\bibfnamefont {E.~S.}\ \bibnamefont {Phinney}},\ }\bibfield  {title} {\bibinfo {title} {{A Practical theorem on gravitational wave backgrounds}},\ }\href@noop {} {\  (\bibinfo {year} {2001})},\ \Eprint {https://arxiv.org/abs/astro-ph/0108028} {arXiv:astro-ph/0108028} \BibitemShut {NoStop}%
\bibitem [{\citenamefont {Regimbau}(2011)}]{Regimbau:2011rp}%
  \BibitemOpen
  \bibfield  {author} {\bibinfo {author} {\bibfnamefont {T.}~\bibnamefont {Regimbau}},\ }\bibfield  {title} {\bibinfo {title} {{The astrophysical gravitational wave stochastic background}},\ }\href {https://doi.org/10.1088/1674-4527/11/4/001} {\bibfield  {journal} {\bibinfo  {journal} {Res. Astron. Astrophys.}\ }\textbf {\bibinfo {volume} {11}},\ \bibinfo {pages} {369} (\bibinfo {year} {2011})},\ \Eprint {https://arxiv.org/abs/1101.2762} {arXiv:1101.2762 [astro-ph.CO]} \BibitemShut {NoStop}%
\bibitem [{\citenamefont {Babak}\ \emph {et~al.}(2023)\citenamefont {Babak}, \citenamefont {Caprini}, \citenamefont {Figueroa}, \citenamefont {Karnesis}, \citenamefont {Marcoccia}, \citenamefont {Nardini}, \citenamefont {Pieroni}, \citenamefont {Ricciardone}, \citenamefont {Sesana},\ and\ \citenamefont {Torrado}}]{Babak:2023lro}%
  \BibitemOpen
  \bibfield  {author} {\bibinfo {author} {\bibfnamefont {S.}~\bibnamefont {Babak}}, \bibinfo {author} {\bibfnamefont {C.}~\bibnamefont {Caprini}}, \bibinfo {author} {\bibfnamefont {D.~G.}\ \bibnamefont {Figueroa}}, \bibinfo {author} {\bibfnamefont {N.}~\bibnamefont {Karnesis}}, \bibinfo {author} {\bibfnamefont {P.}~\bibnamefont {Marcoccia}}, \bibinfo {author} {\bibfnamefont {G.}~\bibnamefont {Nardini}}, \bibinfo {author} {\bibfnamefont {M.}~\bibnamefont {Pieroni}}, \bibinfo {author} {\bibfnamefont {A.}~\bibnamefont {Ricciardone}}, \bibinfo {author} {\bibfnamefont {A.}~\bibnamefont {Sesana}},\ and\ \bibinfo {author} {\bibfnamefont {J.}~\bibnamefont {Torrado}},\ }\bibfield  {title} {\bibinfo {title} {{Stochastic gravitational wave background from stellar origin binary black holes in LISA}},\ }\href {https://doi.org/10.1088/1475-7516/2023/08/034} {\bibfield  {journal} {\bibinfo  {journal} {JCAP}\ }\textbf {\bibinfo {volume} {08}},\ \bibinfo {pages} {034}},\ \Eprint {https://arxiv.org/abs/2304.06368}
  {arXiv:2304.06368 [astro-ph.CO]} \BibitemShut {NoStop}%
\bibitem [{\citenamefont {Lehoucq}\ \emph {et~al.}(2023)\citenamefont {Lehoucq}, \citenamefont {Dvorkin}, \citenamefont {Srinivasan}, \citenamefont {Pellouin},\ and\ \citenamefont {Lamberts}}]{Lehoucq:2023zlt}%
  \BibitemOpen
  \bibfield  {author} {\bibinfo {author} {\bibfnamefont {L.}~\bibnamefont {Lehoucq}}, \bibinfo {author} {\bibfnamefont {I.}~\bibnamefont {Dvorkin}}, \bibinfo {author} {\bibfnamefont {R.}~\bibnamefont {Srinivasan}}, \bibinfo {author} {\bibfnamefont {C.}~\bibnamefont {Pellouin}},\ and\ \bibinfo {author} {\bibfnamefont {A.}~\bibnamefont {Lamberts}},\ }\bibfield  {title} {\bibinfo {title} {{Astrophysical uncertainties in the gravitational-wave background from stellar-mass compact binary mergers}},\ }\href {https://doi.org/10.1093/mnras/stad2917} {\bibfield  {journal} {\bibinfo  {journal} {Mon. Not. Roy. Astron. Soc.}\ }\textbf {\bibinfo {volume} {526}},\ \bibinfo {pages} {4378} (\bibinfo {year} {2023})},\ \Eprint {https://arxiv.org/abs/2306.09861} {arXiv:2306.09861 [astro-ph.HE]} \BibitemShut {NoStop}%
\bibitem [{\citenamefont {Speagle}(2020)}]{Speagle:2019ivv}%
  \BibitemOpen
  \bibfield  {author} {\bibinfo {author} {\bibfnamefont {J.~S.}\ \bibnamefont {Speagle}},\ }\bibfield  {title} {\bibinfo {title} {{dynesty: a dynamic nested sampling package for estimating Bayesian posteriors and evidences}},\ }\href {https://doi.org/10.1093/mnras/staa278} {\bibfield  {journal} {\bibinfo  {journal} {Mon. Not. Roy. Astron. Soc.}\ }\textbf {\bibinfo {volume} {493}},\ \bibinfo {pages} {3132} (\bibinfo {year} {2020})},\ \Eprint {https://arxiv.org/abs/1904.02180} {arXiv:1904.02180 [astro-ph.IM]} \BibitemShut {NoStop}%
\bibitem [{\citenamefont {Abac}\ \emph {et~al.}(2026{\natexlab{b}})\citenamefont {Abac} \emph {et~al.}}]{Virgo:2025aai}%
  \BibitemOpen
  \bibfield  {author} {\bibinfo {author} {\bibfnamefont {A.~G.}\ \bibnamefont {Abac}} \emph {et~al.} (\bibinfo {collaboration} {Virgo, KAGRA, LIGO Scientific}),\ }\bibfield  {title} {\bibinfo {title} {{Upper limits on the isotropic gravitational-wave background from the first part of LIGO, Virgo, and KAGRA{\textquoteright}s fourth observing run}},\ }\href {https://doi.org/10.1103/wq57-sjt2} {\bibfield  {journal} {\bibinfo  {journal} {Phys. Rev. D}\ }\textbf {\bibinfo {volume} {114}},\ \bibinfo {pages} {042001} (\bibinfo {year} {2026}{\natexlab{b}})},\ \Eprint {https://arxiv.org/abs/2508.20721} {arXiv:2508.20721 [gr-qc]} \BibitemShut {NoStop}%
\end{thebibliography}%
\clearpage
\onecolumngrid
\appendix
\section{Velocity-dependent one-scale evolution and some important analytic formulas}
\label{app:vos}

The loop production function $A_\beta(t)$ entering Eq.~\eqref{eq:omega_gw_ng}
is obtained from the velocity-dependent one-scale description of the
long-string network. We write the long-string correlation length as
$L=\xi(t)t$, where $\xi(t)$ is dimensionless, and denote the RMS string
velocity by $\tilde v$. The coupled evolution equations are \cite{Martins:1996jp,Martins:2000cs,Sousa:2013aaa,Auclair:2019wcv}
\begin{align}
\frac{d\rho_R}{dz} &=
-\frac{4}{z}\rho_R,
\label{eq:vos_radiation}
\\
\frac{d\rho_\omega}{dz} &=
-\frac{3(1+\omega)}{z}
\frac{H}{\tilde H}
\rho_\omega,
\label{eq:vos_stiff}
\\
\frac{dt}{dz} &=
\frac{1}{\tilde{\mathcal H}z},
\label{eq:vos_time}
\\
\frac{d\xi}{dz} &=
\frac{1}{t\tilde{\mathcal H}z}
\left[
Ht\xi(1+\tilde v)^2
+\frac{1}{2}\tilde c\,\tilde v
-\xi
\right],
\label{eq:vos_xi}
\\
\frac{d\tilde v}{dz} &=
\frac{1-\tilde v^2}{\tilde{\mathcal H}z}
\left[
\frac{k(\tilde v)}{\xi t}
-2H\tilde v
\right],
\label{eq:vos_velocity}
\\
\frac{da}{dz} &=
\frac{a}{z}.
\label{eq:vos_scale_factor}
\end{align}

Here $\rho_R$ is the radiation energy density, $\rho_\omega$ is the energy
density of the component with equation of state $\omega$, and
\[
\tilde H =
H+\frac{1}{3g_{*s}}
\frac{d g_{*s}}{dt}.
\]
The parameter $\tilde c$ is the loop-chopping efficiency. The momentum
parameter is \cite{Cui:2017ufi,Cui:2018rwi}
\begin{equation}
k(\tilde v)=
\frac{2\sqrt{2}}{\pi}
(1-\tilde v^2)
(1+2\sqrt{2}\tilde v^3)
\frac{1-8\tilde v^6}{1+8\tilde v^6}.
\label{eq:k_v}
\end{equation}

The loop production efficiency is then
\begin{equation}
A_\beta(t)=
\frac{\tilde c\,\tilde v}{\sqrt{2}\,\xi^3}.
\label{eq:A_beta}
\end{equation}

In the numerical calculation we solve Eqs.~\eqref{eq:vos_radiation}--
\eqref{eq:vos_scale_factor} across the transition from kination to radiation
domination, rather than imposing an instantaneous change in $A_\beta$. This
allows the string network to respond continuously to the changing expansion
rate.

Although the Bayesian analysis uses numerically generated spectra, it is useful
to summarize the analytic behaviour of the stiff-enhanced part of the
cosmic-string background. Above the break frequency associated with the end of
the stiff epoch, the spectrum is well approximated by \cite{Gouttenoire:2019kij}
\begin{equation}
\Omega_{\rm GW}(f)
\simeq
\Omega_{\rm GW}^{{\rm plt},\infty}
\left(
\frac{f}{f_{\rm brk}^{\rm stiff}}
\right)^\gamma ,
\qquad
f_{\rm brk}^{\rm stiff}<f<f_{\rm UV}.
\label{eq:analytic_stiff_spectrum}
\end{equation}

The break frequency is approximately
\begin{equation}
f_{\rm brk}^{\rm stiff}
\simeq
0.08\,{\rm Hz}
\left(
\frac{10^{-12}}{G\mu}
\right)^{1/2}
\left(
\frac{T_{\rm end}}{{\rm GeV}}
\right).
\label{eq:fbrk_stiff_app}
\end{equation}

The radiation-era plateau amplitude is approximated by
\begin{equation}
\Omega_{\rm GW}^{{\rm plt},\infty}
\simeq
\frac{128\pi \mathcal F_\alpha G\mu}{9}
\frac{A_R}{\epsilon_R}
\Omega_R
\left[
(1+\epsilon_R)^{3/2}-1
\right],
\label{eq:plateau_app}
\end{equation}
where
\begin{equation}
\epsilon_R=
\frac{\alpha}{\Gamma G\mu},
\qquad
A_R\simeq 5.4,
\qquad
\Omega_R\simeq 9\times 10^{-5}.
\label{eq:epsilon_R_app}
\end{equation}

For kination, $\gamma=1$, so the stiff-enhanced part of the spectrum scales as
\begin{equation}
\Omega_{\rm GW}(f)\propto f .
\label{eq:kination_linear_app}
\end{equation}

For completeness, we quote the analytic expression for the high-frequency
spectral slope generated by a general non-standard expansion history. If the
background energy density scales with effective equation-of-state parameters
$\omega$ and $\omega'$ at loop formation and loop emission, respectively, then \cite{Gouttenoire:2019kij}
\begin{equation}
\gamma =
2
\left[
\frac{
3(1+\omega')+(1+\omega)-3(1+\omega)(1+\omega')
}{
(1+\omega)\left[2-3(1+\omega')\right]
}
\right].
\label{eq:gamma_general}
\end{equation}

For loops formed and radiating during kination, $\omega=\omega'=1$, giving
\begin{equation}
\gamma=1.
\label{eq:gamma_kination}
\end{equation}

Thus the high-frequency part of the Nambu--Goto spectrum grows linearly with
frequency during a pure kination epoch, until the ultraviolet cutoff associated
with the earliest scaling time is reached.

The duration of the kination era is specified by $T_{\rm start}$ and
$T_{\rm end}$, denoting the temperatures at which kination begins and ends,
respectively. For a general equation of state $\omega$, the start temperature
can be written as
\begin{equation}
T_{\rm start}\simeq
10^{-2.40+\frac{24.10}{1+\omega}}\,
\left(
\frac{H_{\rm start}}{10^{13}\,{\rm GeV}}
\right)^{\frac{2}{3(1+\omega)}}
\left(
\frac{g_{*,{\rm end}}}{10.75}
\right)^{-\frac{1}{3(1+\omega)}}
\left(
\frac{T_{\rm end}}{4\,{\rm MeV}}
\right)^{1-\frac{4}{3(1+\omega)}}
{\rm GeV}.
\label{eq:T_start_app}
\end{equation}

For kination, $\omega=1$, this reduces to
\begin{equation}
T_{\rm start}\simeq
10^{9.65}\,{\rm GeV}
\left(
\frac{H_{\rm start}}{10^{13}\,{\rm GeV}}
\right)^{1/3}
\left(
\frac{g_{*,{\rm end}}}{10.75}
\right)^{-1/6}
\left(
\frac{T_{\rm end}}{4\,{\rm MeV}}
\right)^{1/3}.
\label{eq:T_start_kination_app}
\end{equation}

In the Nambu--Goto case we do not impose a particle-production cutoff. The
high-frequency endpoint is instead associated with the earliest time ($t_{\rm scl}$) at which
the scaling description applies. We define
\begin{equation}
T_{\rm scl}=
\min\left[T_{\rm start},T_F\right],
\label{eq:T_scl_app}
\end{equation}
where $T_F$ is the string-formation temperature. Taking
\begin{equation}
T_F^{\rm max}
\simeq
v_\Phi
\simeq
3.16\times 10^{12}\,{\rm GeV}
\left(
\frac{G\mu}{10^{-12}}
\right)^{1/2},
\label{eq:TF_app}
\end{equation}
the corresponding Nambu--Goto scaling cutoff is
\begin{equation}
f_{\rm NG}^{\rm scl}
\simeq
4.5\times 10^9\,{\rm Hz}
\left(
\frac{10^{-12}}{G\mu}
\right)^{1/2}
\left(
\frac{T_{\rm scl}}{10^{10}\,{\rm GeV}}
\right).
\label{eq:f_NG_scl_app}
\end{equation}

We impose the BBN bound on the total gravitational-wave energy density \cite{Peimbert:2016bdg},
\begin{equation}
\int_{f_{\rm low}}^{f_{\rm high}}
df\,f^{-1}\Omega_{\rm GW}(f)h^2
\lesssim
5.6\times 10^{-6}\Delta N_{\rm eff}.
\label{eq:bbn_bound_app}
\end{equation}

In addition, parameter points are required to satisfy the current ground-based
stochastic-background upper limits. In practice, we impose this constraint by
checking the predicted spectrum at the reference frequency used in the
ground-based stochastic searches.
\begin{figure*}
    \centering
    \includegraphics[width=.5\linewidth]{figures/lisa_sigma_G.pdf}\includegraphics[width=.5\linewidth]{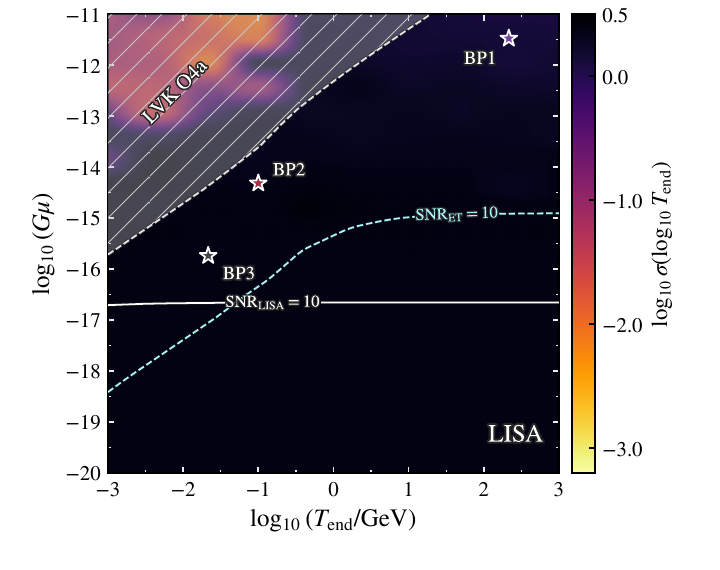}
    \includegraphics[width=.5\linewidth]{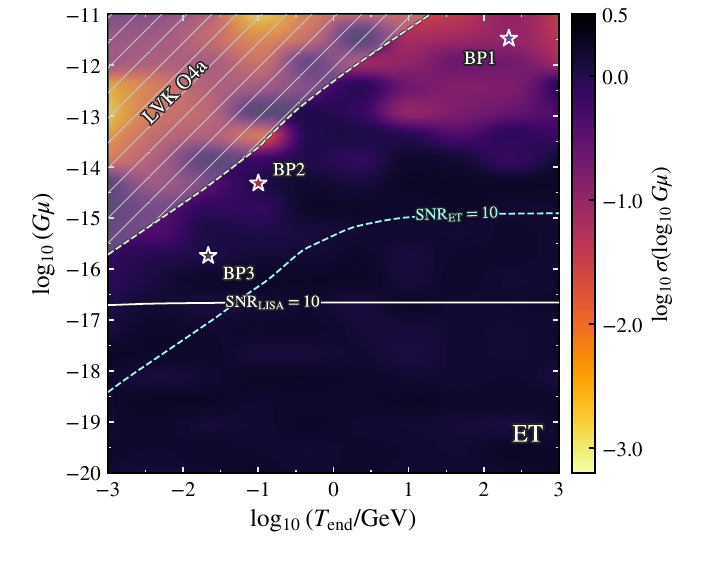}\includegraphics[width=.5\linewidth]{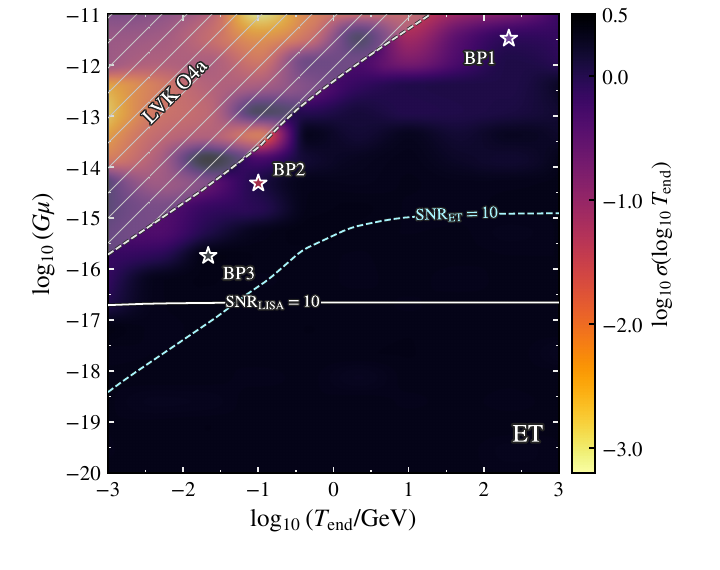}
    \includegraphics[width=.5\linewidth]{figures/gain_Gmu_best.pdf}\includegraphics[width=.5\linewidth]{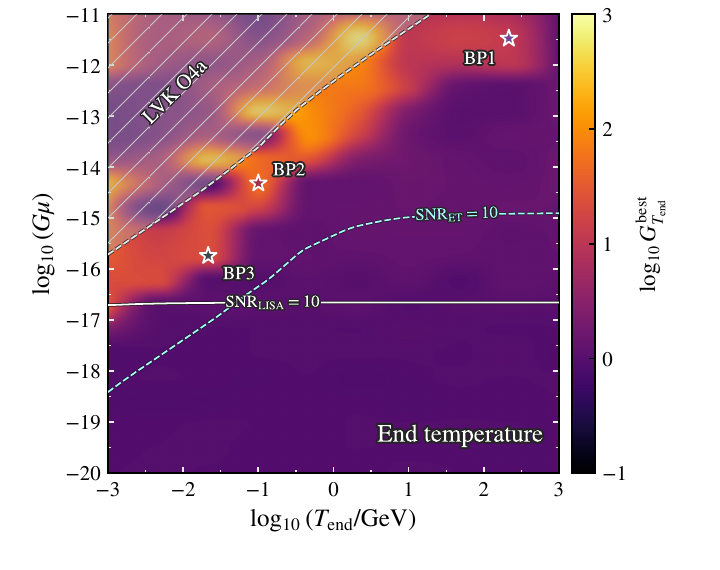}

\caption{
\textbf{Additional cosmological parameter
reconstruction diagnostics.} 
Marginalized posterior uncertainties in
$\log_{10}G\mu$ (left) and
$\log_{10}T_{\rm end}$ (right) for
LISA (top) and ET (middle), with logarithmic
best-standalone joint gains (bottom).
The upper-left and lower-left panels
repeat the corresponding main-text maps
for convenience. Hatching indicates the
LVK O4a exclusion; SNR contours and
stars identify detector sensitivity
thresholds and BP1--BP3, respectively.
}
\label{fig:supp_maps}

\end{figure*}
\section{Likelihood, foregrounds, and parameter choices}\label{app:lisaET_likelihood}
\subsection{LISA band}

We use the same frequency-domain LISA likelihood construction as in our
previous stochastic-background reconstruction analyses~\cite{Datta:2026fav,
Datta:2026ffs,Datta:2026hka,Datta:2026udh}. The only change is the
cosmological signal sector: here the source is a one-parameter Nambu--Goto
cosmic-string spectrum, described by $G\mu$, with either a standard
radiation-dominated history or an early kination epoch. The kination imprint is
mapped on the $(T_{\rm end},G\mu)$ plane.

The observation is divided into $N_{\rm seg}$ approximately stationary segments
of duration $T$. For each segment $\kappa$ and positive Fourier bin $f_k$, we
define the TDI data vector
\begin{equation}
{\bf d}_{\kappa k}
=
\begin{pmatrix}
\tilde d_A^\kappa(f_k)\\
\tilde d_E^\kappa(f_k)\\
\tilde d_T^\kappa(f_k)
\end{pmatrix}.
\label{eq:app_lisa_data_vector}
\end{equation}
The Fourier frequencies are
\begin{equation}
f_k=k\Delta f,
\qquad
\Delta f=\frac{1}{T},
\qquad
k=0,1,\ldots,\frac{N}{2},
\label{eq:app_lisa_frequencies}
\end{equation}
where $N=T/\Delta t$ and $f_s=1/\Delta t$.

We assume that ${\bf d}_{\kappa k}$ is drawn from a zero-mean complex Gaussian
distribution with covariance
\begin{equation}
C_k(\theta)
=
\frac{Tf_s^2}{2}
\begin{pmatrix}
P_A(f_k;\theta) & 0 & 0\\
0 & P_E(f_k;\theta) & 0\\
0 & 0 & P_T(f_k;\theta)
\end{pmatrix}.
\label{eq:app_lisa_covariance}
\end{equation}
The diagonal form follows from working in the approximately noise-orthogonal
$A,E,T$ basis. In the null-channel approximation,
\begin{equation}
P_A=N_A+S_A,
\qquad
P_E=N_E+S_E,
\qquad
P_T=N_T,
\label{eq:app_null_channel}
\end{equation}
where all quantities are evaluated at $f$ and depend on the parameter vector
$\theta$. The $T$ channel is therefore used to constrain the instrumental noise,
while the $A$ and $E$ channels contain the stochastic signal.

For a single segment and frequency bin,
\begin{equation}
p({\bf d}_{\kappa k}|\theta)
=
\frac{1}{\pi^3\det C_k(\theta)}
\exp\left[
-{\bf d}_{\kappa k}^{\dagger}
C_k^{-1}(\theta)
{\bf d}_{\kappa k}
\right].
\label{eq:app_single_bin_likelihood}
\end{equation}
Assuming independence between segments and Fourier bins, the full likelihood is
\begin{equation}
{\cal L}_{\rm LISA}(\theta)
=
\prod_{\kappa=1}^{N_{\rm seg}}
\prod_{k=1}^{N/2}
p({\bf d}_{\kappa k}|\theta).
\label{eq:app_lisa_full_likelihood}
\end{equation}
Dropping additive constants independent of $\theta$, the log-likelihood is
\begin{equation}
\begin{aligned}
\ln{\cal L}_{\rm LISA}
=
-\sum_{\kappa=1}^{N_{\rm seg}}
\sum_{k=1}^{N/2}
\Bigg\{
&\ln\!\left[
P_A P_E P_T
\right]_{f_k}
\\
&+
\frac{2}{Tf_s^2}
\left[
\frac{|\tilde d_A^\kappa|^2}{P_A}
+
\frac{|\tilde d_E^\kappa|^2}{P_E}
+
\frac{|\tilde d_T^\kappa|^2}{P_T}
\right]_{f_k}
\Bigg\}.
\end{aligned}
\label{eq:app_lisa_loglike}
\end{equation}
Equivalently, using the null-channel model explicitly,
\begin{equation}
\begin{aligned}
\ln{\cal L}_{\rm LISA}
=
-\sum_{\kappa=1}^{N_{\rm seg}}
\sum_{k=1}^{N/2}
\Bigg\{
&\ln\!\left[
(N_A+S_A)(N_E+S_E)N_T
\right]_{f_k}
\\
&+
\frac{2}{Tf_s^2}
\left[
\frac{|\tilde d_A^\kappa|^2}{N_A+S_A}
+
\frac{|\tilde d_E^\kappa|^2}{N_E+S_E}
+
\frac{|\tilde d_T^\kappa|^2}{N_T}
\right]_{f_k}
\Bigg\}.
\end{aligned}
\label{eq:app_lisa_loglike_null}
\end{equation}

The stochastic signal entering the $A$ and $E$ channels is
\begin{equation}
S_j(f;\theta)
=
{\cal R}_j(f)
\left[
\Omega_{\rm CS}^{X}(f)
+
\Omega_{\rm DWD}(f)
+
\Omega_{\rm CBC}(f)
\right],
\qquad
j=A,E,
\label{eq:app_lisa_signal_channels}
\end{equation}
where $X={\rm rad}$ or ${\rm kin}$ and ${\cal R}_j(f)$ is the LISA response
function for channel $j$. The cosmic-string component is either
\begin{equation}
\Omega_{\rm CS}^{\rm rad}(f;G\mu)
\end{equation}
or
\begin{equation}
\Omega_{\rm CS}^{\rm kin}(f;G\mu,T_{\rm end}).
\end{equation}

The unresolved Galactic double-white-dwarf foreground is described by the same
flexible broken-power-law template used in our previous LISA analyses,
\begin{equation}
\Omega_{\rm DWD}(f)
=
\frac{
A_1(f/f_{\rm ref})^{\alpha_1}
}{
1+A_2(f/f_{\rm ref})^{\alpha_2}
}.
\label{eq:app_dwd_model}
\end{equation}
The extragalactic compact-binary foreground is modelled as
\begin{equation}
\Omega_{\rm CBC}(f)
=
\Omega_{\rm ast}
\left(
\frac{f}{f_{\rm ref}}
\right)^\varepsilon .
\label{eq:app_cbc_model}
\end{equation}

The instrumental noise spectra $N_A$, $N_E$, and $N_T$ are computed from the
LISA acceleration and optical-path noise levels, parameterised by
$N_{\rm acc}$ and $\delta x$. Thus the LISA parameter vector is 
\begin{equation}
\theta_{\rm LISA}
=
\{
\log_{10}G\mu,
\log_{10}T_{\rm end},
\log_{10}N_{\rm acc},
\log_{10}\delta x,
\log_{10}A_1,
\alpha_1,
\log_{10}A_2,
\alpha_2,
\log_{10}\Omega_{\rm ast},
\varepsilon
\}.
\label{eq:app_lisa_params}
\end{equation}
The priors on the nuisance parameters are
\begin{align}
\log_{10}N_{\rm acc} &\in [-16.0,-13.7], \\
\log_{10}\delta x &\in [-13.0,-10.7], \\
\log_{10}A_1 &\in [-18.0,-5.0], \\
\alpha_1 &\in [-15.0,-3.0], \\
\log_{10}A_2 &\in [-10.0,5.0], \\
\alpha_2 &\in [-10.0,-1.0], \\
\log_{10}\Omega_{\rm ast} &\in [-15.0,-8.0], \\
\varepsilon &\in [0,1].
\end{align}
The prior on $\log_{10}G\mu$ is chosen to cover the injected scan range. For
the evidence maps, the injected spectra are generated on the
$(T_{\rm end},G\mu)$ plane, while the likelihood marginalises over $G\mu$ and
the foreground and instrumental nuisance parameters.
\begin{figure*}[t]
\centering
\includegraphics[width=.5\linewidth]
{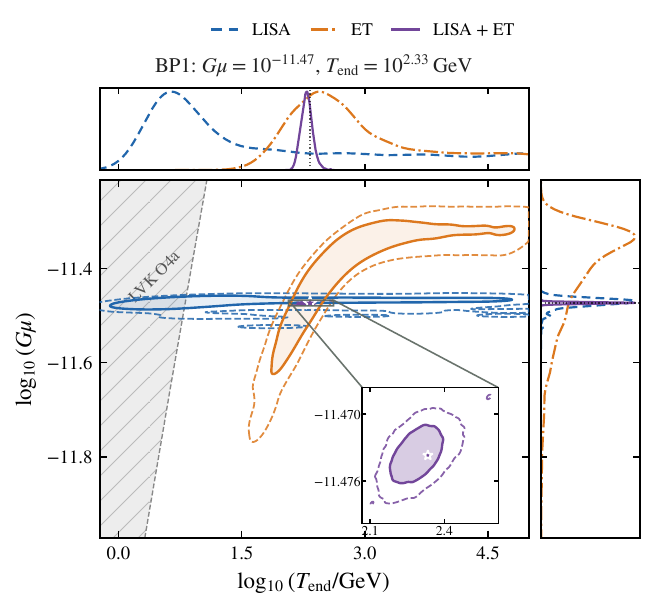}\includegraphics[width=.5\linewidth]
{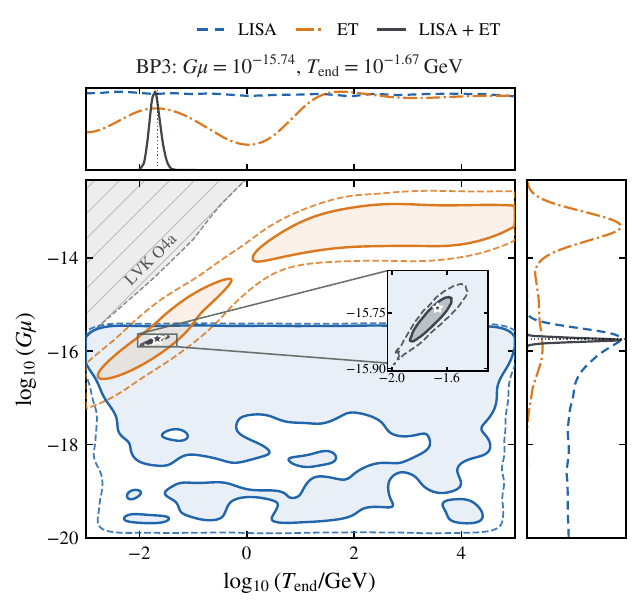}

\caption{
\textbf{Complementary LISA--ET constraints at
BP1 and BP3.}
LISA-only (blue dashed), ET-only
(orange dash-dotted), and joint
LISA--ET (solid) posteriors in the
$(\log_{10}T_{\rm end},\log_{10}G\mu)$
plane for BP1 (left) and BP3 (right).
The insets magnify the joint credible
regions, and stars mark the injected
parameters.
}
\label{fig:supp_bp13}

\end{figure*}
\subsection{Einstein Telescope band}
\label{app:et_likelihood}

For the Einstein Telescope we use a standard cross-correlation likelihood for
an isotropic stochastic gravitational-wave background. We treat ET as a network
of interferometers and denote the cross-correlation estimator for a detector
pair $(I,J)$ in frequency bin $f_k$ by $\hat C_{IJ}(f_k)$. For a stochastic
background described by $\Omega_{\rm model}^{\rm ET}(f)$, the estimator is
defined such that

\begin{equation}
\left\langle \hat C_{IJ}(f_k)\right\rangle
=
\Omega_{\rm model}^{\rm ET}(f_k).
\label{eq:et_estimator_mean}
\end{equation}

The model entering the ET likelihood is

\begin{equation}
\Omega_{\rm model}^{\rm ET}(f)
=
\Omega_{\rm CS}^{X}(f)
+
\Omega_{\rm CBC}(f),
\qquad
X={\rm rad},{\rm kin},
\label{eq:et_model}
\end{equation}

where $\Omega_{\rm CS}^{X}$ is the Nambu--Goto cosmic-string spectrum in either
the radiation-dominated or kination cosmology. The extragalactic compact-binary
foreground is parametrized as

\begin{equation}
\Omega_{\rm CBC}(f)
=
\Omega_{\rm ast}
\left(
\frac{f}{f_{\rm ref}}
\right)^\varepsilon .
\label{eq:et_cbc}
\end{equation}

For a detector pair $(I,J)$, the variance of the cross-correlation estimator is

\begin{equation}
\sigma_{IJ}^2(f_k)
=
\frac{1}{2T_{\rm obs}\Delta f_k}
\left[
\Omega_{\rm noise}^{IJ}(f_k)
\right]^2 ,
\label{eq:et_sigma_pair}
\end{equation}

where $T_{\rm obs}$ is the observation time and $\Delta f_k$ is the bin width.
The quantity $\Omega_{\rm noise}^{IJ}(f)$ is the stochastic sensitivity of the
baseline $(I,J)$, given by

\begin{equation}
\Omega_{\rm noise}^{IJ}(f)
=
\frac{10\pi^2}{3H_0^2}
\frac{f^3\sqrt{P_I(f)P_J(f)}}{|\gamma_{IJ}(f)|}.
\label{eq:et_omega_noise_pair}
\end{equation}

Here $P_I(f)$ and $P_J(f)$ are the strain-noise power spectral densities of the
two interferometers, and $\gamma_{IJ}(f)$ is the corresponding overlap-reduction
function.

Assuming independent frequency bins and independent baselines, the ET
log-likelihood is

\begin{equation}
\ln{\cal L}_{\rm ET}
=
-\frac{1}{2}
\sum_{(I,J)}
\sum_{k=1}^{N_{\rm bins}}
\left[
\frac{
\left[
\hat C_{IJ}(f_k)
-
\Omega_{\rm model}^{\rm ET}(f_k;\theta)
\right]^2
}{
\sigma_{IJ}^2(f_k)
}
+
\ln\left(2\pi\sigma_{IJ}^2(f_k)\right)
\right].
\label{eq:et_pairwise_likelihood}
\end{equation}

For the numerical analysis, the information from the independent ET baselines
can equivalently be compressed into an effective estimator
$\hat\Omega_{\rm ET}(f_k)$ with variance $\sigma_{\rm ET}^2(f_k)$. The effective
variance is defined by inverse-variance weighting,

\begin{equation}
\frac{1}{\sigma_{\rm ET}^2(f_k)}
=
\sum_{(I,J)}
\frac{1}{\sigma_{IJ}^2(f_k)} .
\label{eq:et_effective_sigma}
\end{equation}

Equivalently, one may define an effective ET stochastic noise curve
$\Omega_{\rm noise,ET}(f)$ through

\begin{equation}
\sigma_{\rm ET}^2(f_k)
=
\frac{
\Omega_{\rm noise,ET}^2(f_k)
}{
2T_{\rm obs}\Delta f_k
}.
\label{eq:et_effective_noise}
\end{equation}

With this definition, the ET likelihood reduces to the compact form

\begin{equation}
\ln{\cal L}_{\rm ET}
=
-\frac{1}{2}
\sum_{k=1}^{N_{\rm bins}}
\left[
\frac{
\left[
\hat\Omega_{\rm ET}(f_k)
-
\Omega_{\rm model}^{\rm ET}(f_k;\theta)
\right]^2
}{
\sigma_{\rm ET}^2(f_k)
}
+
\ln\left(2\pi\sigma_{\rm ET}^2(f_k)\right)
\right].
\label{eq:et_effective_likelihood}
\end{equation}

In our forecasts we use an Asimov data set, so that no particular random noise
realization biases the parameter recovery. For each injected point on the
$(T_{\rm end},G\mu)$ plane, the mock ET data are set equal to the injected
spectrum,

\begin{equation}
\hat\Omega_{\rm ET}(f_k)
=
\Omega_{\rm model}^{\rm ET}(f_k;\theta_{\rm inj}).
\label{eq:et_asimov}
\end{equation}

When the covariance is fixed by the ET design sensitivity and is independent of
the sampled parameters, the normalization term
$\ln(2\pi\sigma_{\rm ET}^2)$ is independent of the model parameters. It can
therefore be dropped for posterior sampling and for Bayes-factor ratios between
models using the same covariance. This gives the relative log-likelihood

\begin{equation}
\ln{\cal L}_{\rm ET}^{\rm rel}
=
-\frac{1}{2}
\sum_{k=1}^{N_{\rm bins}}
\frac{
\left[
\hat\Omega_{\rm ET}(f_k)
-
\Omega_{\rm model}^{\rm ET}(f_k;\theta)
\right]^2
}{
\sigma_{\rm ET}^2(f_k)
},
\label{eq:et_relative_likelihood}
\end{equation}

with

\begin{equation}
\sigma_{\rm ET}^2(f_k)
=
\frac{
\Omega_{\rm noise,ET}^2(f_k)
}{
2T_{\rm obs}\Delta f_k
}.
\label{eq:et_relative_sigma}
\end{equation}

Equations~\eqref{eq:et_relative_likelihood} and
\eqref{eq:et_relative_sigma} are the simplified effective likelihood used in
the main numerical analysis.

\section{Additional diagnostics}
\label{app:additional_diagnostics}

We provide additional reconstruction diagnostics to
complement the Bayesian model-selection results discussed
in the main text. Figure~\ref{fig:supp_maps} presents
the marginalized posterior uncertainties in the
cosmic-string tension $G\mu$ and the end-of-kination
temperature $T_{\rm end}$ for LISA and ET separately,
together with the corresponding joint reconstruction
gains. The upper-left and lower-left panels reproduce
the string-tension maps shown in the main text for
convenience, while the remaining panels extend the
comparison to ET-only reconstruction and the
determination of $T_{\rm end}$.

The maps demonstrate that the two cosmological
parameters need not be reconstructed with comparable
precision. While $G\mu$ largely controls the
background amplitude, $T_{\rm end}$ determines the
characteristic location of the kination-induced
spectral deformation. Their reconstruction therefore
depends differently on the available frequency coverage.
The best-standalone gain,
$G_{\theta}^{\rm best}$, isolates regions where
joint LISA--ET inference improves upon both individual
observations. These gains quantify parameter
precision conditional on the kination hypothesis
and should be distinguished from the Bayesian
evidence for kination itself.

The origin of this complementarity is further
illustrated in Fig.~\ref{fig:supp_bp13}, which
compares the standalone and joint posteriors
for BP1 and BP3, supplementing the BP2 example
presented in the main text. The benchmarks
represent different signal-strength regimes.
At BP1, LISA constrains the string tension
within a comparatively narrow range while
retaining a temperature degeneracy; ET provides
a differently oriented constraint, leading
to a more localized joint posterior.
At BP3, the LISA-only posterior is much less
informative and exhibits extended, structured
allowed regions. Nevertheless, combining the
complementary spectral information substantially
restricts the joint parameter space.
Together with BP2, these cases illustrate
that multiband gains depend on the relative
orientation and information content of the
standalone constraints, rather than simply
on their individual signal-to-noise ratios.

\begin{figure*}[t]
\centering
\includegraphics[width=1\linewidth]
{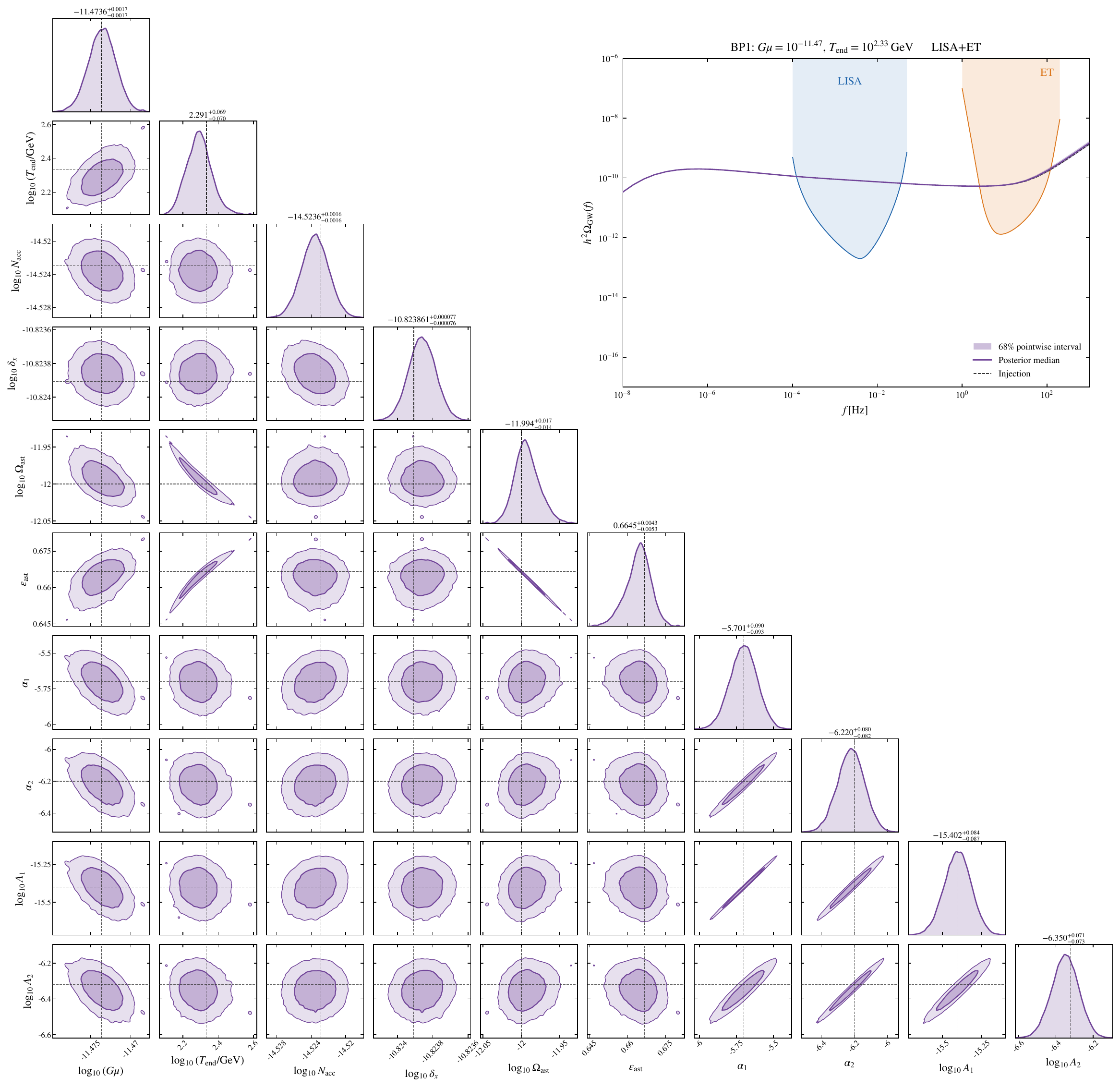}

\caption{
\textbf{Full ten-dimensional LISA--ET
reconstruction at BP1.}
Joint posterior distributions of the
cosmological and nuisance parameters,
with injected values indicated by
dotted lines. The upper-right panel
compares the posterior spectral
reconstruction with the injected
cosmic-string background and the
LISA and ET sensitivity bands.
}
\label{fig:supp_corner_bp1}

\end{figure*}

\begin{figure*}[t]
\centering
\includegraphics[width=1\linewidth]
{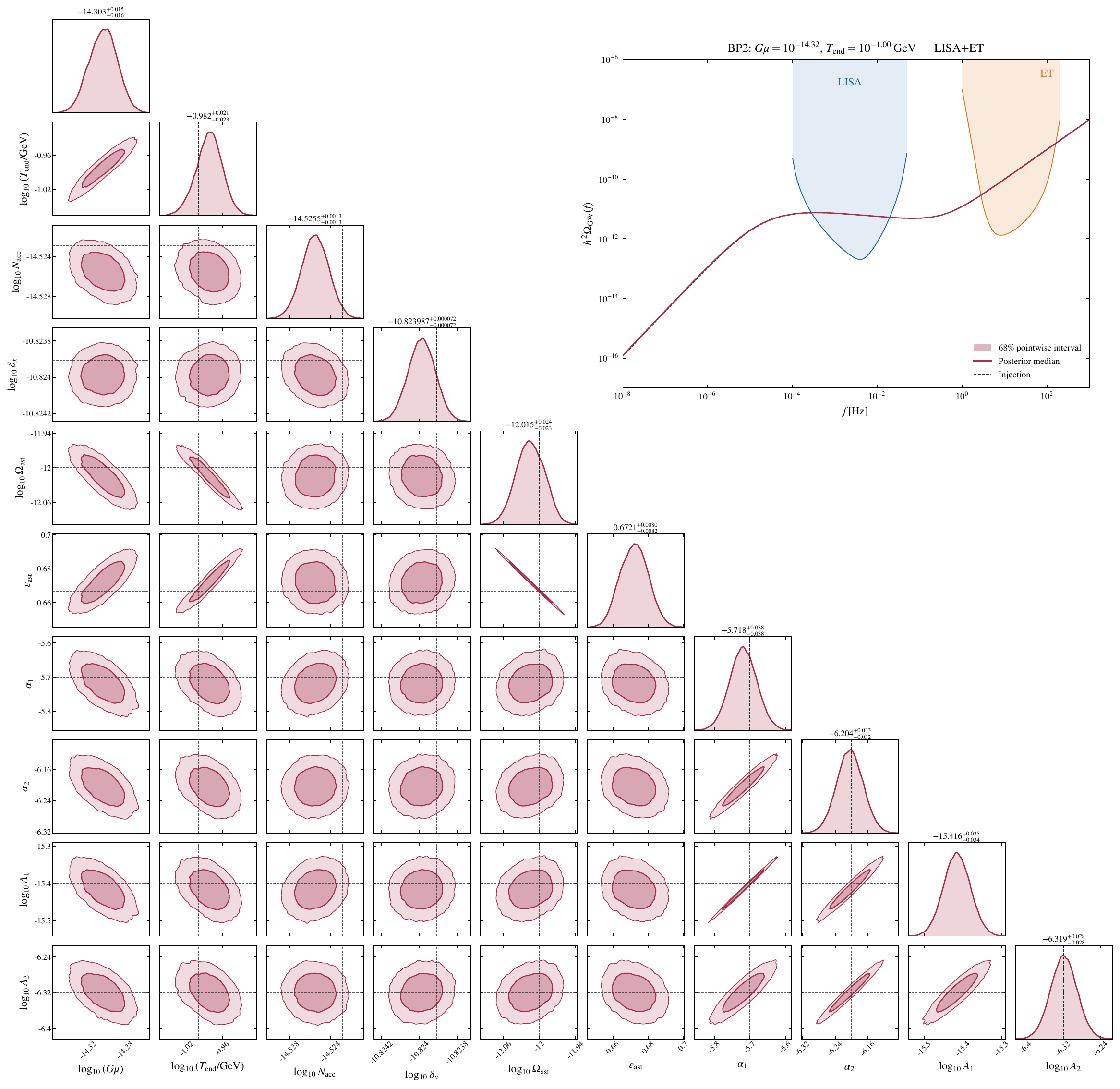}

\caption{
\textbf{Full ten-dimensional LISA--ET
reconstruction at BP2.}
Joint posterior distributions showing
the correlations between
$(T_{\rm end},G\mu)$ and the
instrumental and astrophysical
nuisance parameters. Dotted lines
mark the injections; the upper-right
panel shows the corresponding
spectral reconstruction.
}
\label{fig:supp_corner_bp2}

\end{figure*}

\begin{figure*}[t]
\centering
\includegraphics[width=1\linewidth]
{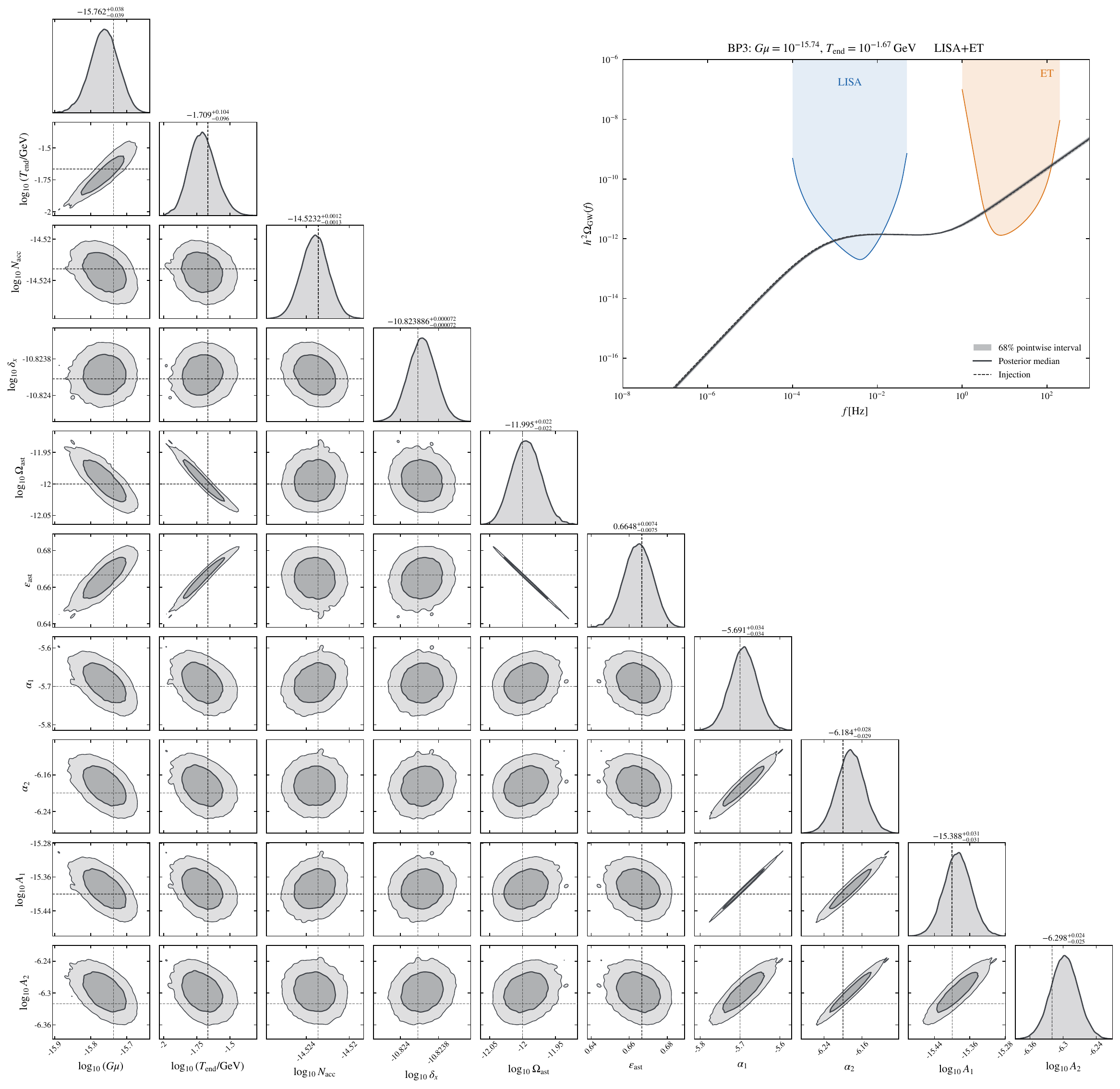}

\caption{
\textbf{Full ten-dimensional LISA--ET
reconstruction at BP3.}
Joint cosmological and nuisance-parameter
posteriors for the weakest LISA-signal
benchmark. Dotted lines indicate
the injected values, while the
upper-right panel compares the
reconstructed and injected
gravitational-wave spectra.
}
\label{fig:supp_corner_bp3}

\end{figure*}

Finally, Figs.~\ref{fig:supp_corner_bp1}--
\ref{fig:supp_corner_bp3} display the complete
ten-dimensional joint LISA--ET posterior
distributions for BP1--BP3, including the
cosmological parameters and the instrumental
and astrophysical nuisance sectors. The
corresponding spectral reconstructions are
shown alongside the corner plots, allowing
comparison between the injected spectra
and their posterior predictions. These
diagnostics expose correlations that are
hidden in the two-dimensional marginalized
distributions and provide a complementary
assessment of parameter recovery under the
full nuisance-marginalized likelihood.

\end{document}